\documentclass[acmtog,nonacm]{acmart}

\setcopyright{none}

\usepackage{booktabs}
\usepackage{makecell}
\usepackage{placeins}
\usepackage{graphicx}
\usepackage{multirow}

\acmJournal{TOG}

\title{Prior-informed Design: Text-to-Design Generation with Multimodal Priors}
\author{Shirong Yang}
\email{yangshr2024@shanghaitech.edu.cn}
\affiliation{%
  \institution{School of Information Science and Technology, ShanghaiTech University}
  \streetaddress{393 Middle Huaxia Road, Pudong New Area}
  \city{Shanghai}
  \country{China}
}
\author{Ying Cao}
\authornote{Corresponding author: Ying Cao.}
\email{caoying59@gmail.com}
\affiliation{%
  \institution{School of Information Science and Technology, ShanghaiTech University}
  \streetaddress{393 Middle Huaxia Road, Pudong New Area}
  \city{Shanghai}
  \country{China}
}

\begin{abstract}
Graphic design generation from text has recently achieved remarkable progress, where various generative models have been developed to synthesize visually appealing and editable designs. Existing models rely heavily on design data during training to acquire all knowledge required for design generation and, therefore, suffer from the scarcity of high-quality layered data in the graphic design domain. In this paper, we present a data-efficient framework for graphic design generation, \textbf{Pr}ior-\textbf{i}nformed \textbf{De}sign (PriDe), which effectively capitalizes on readily available design-related knowledge from two frozen pre-trained models: a large language model and a text-to-image model,
instead of learning all design knowledge from scratch. To fully leverage multimodal priors from the pre-trained models, the proposed framework trains a generative model of residuals in a design latent space, where the residual is defined relative to an encoded prior design directly constructed using the pre-trained models, and condition the model on prior designs by decoupling multimodal design knowledge from them and augmenting the model tokens of a specific type with the most relevant knowledge.  
Through the effective use of the pre-trained multimodal knowledge, our framework reduces the burden of the generator in learning rich design knowledge, thus achieving data efficiency\textemdash it allows us to train a strong design generative model using limited data.
Our experiments show that our method outperforms existing open approaches,
and is 
better than 
proprietary 
models, 
despite being trained on only 10K layered designs.
Furthermore, we show that our method can work reasonably well even in low-data regime, demonstrating its superior data efficiency.

\end{abstract}


\begin{teaserfigure}
  \centering
  \includegraphics[width=\textwidth]{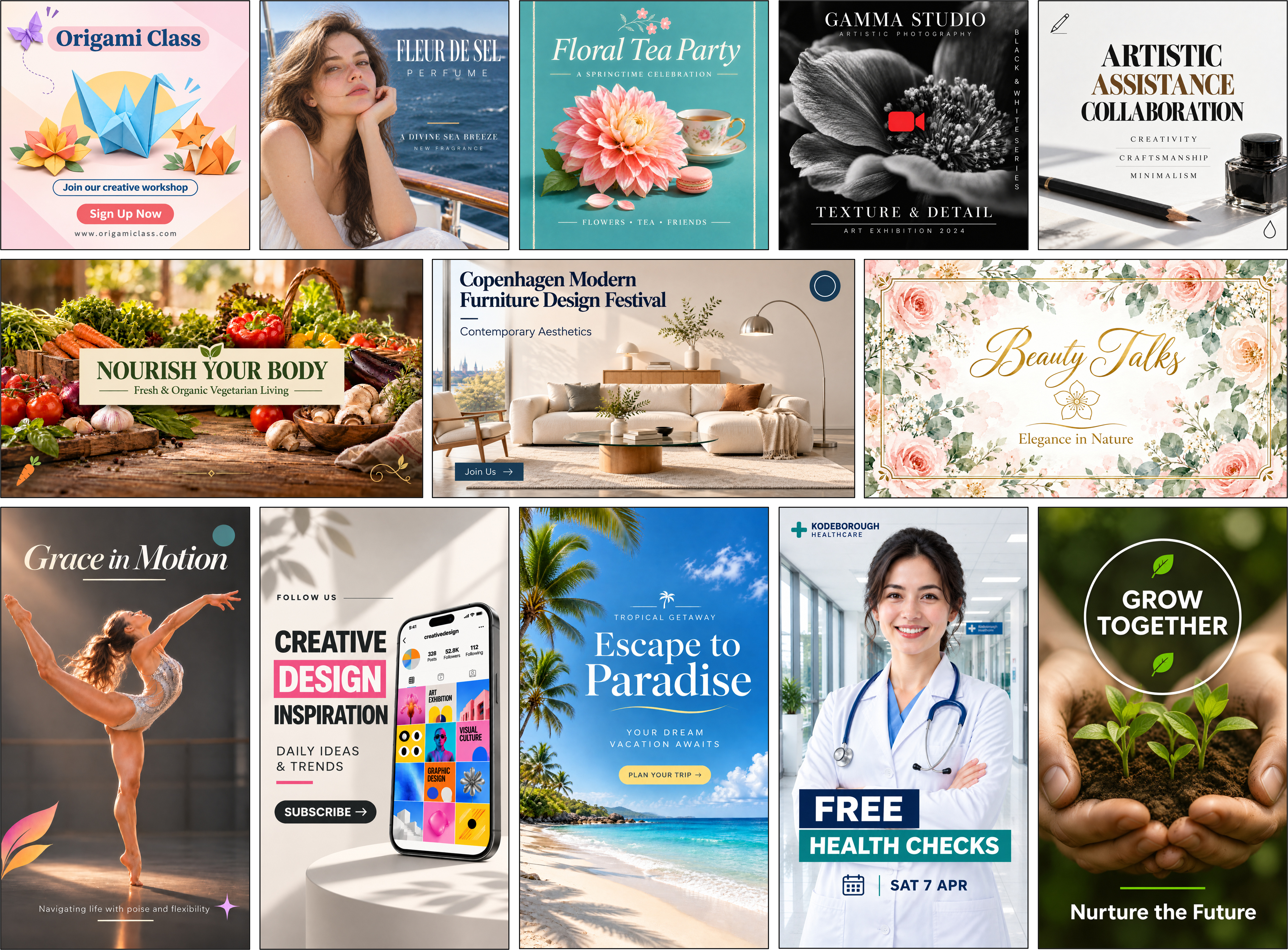}
  \caption{Layered graphic designs generated by our data-efficient \textit{PriDe} framework, which leverages multimodal prior knowledge from two pre-trained frozen large models (a large language model and a text-to-image model)
  to achieve high generation quality with limited layered graphic design data.
  }
  \Description{Teaser grid of generated graphic designs at three aspect ratios produced by the PriDe model: square 576x576 designs in the top row, landscape  1024x576 designs in the middle row, and portrait 576x1024 designs in the bottom row. The examples illustrate that PriDe produces coherent, layout-aware, typography-conscious designs across multiple canvas sizes.}
  \label{fig:teaser}
\end{teaserfigure}

\begin{document}\sloppy

\maketitle

\section{Introduction}

Text-to-design generation, which aims to generate high-quality and diverse graphic designs from input design intentions, has attracted a growing research interest and witnessed a promising advancement in past few years. Recent deep generative models for graphic designs are capable of synthesizing layered designs of great visual quality and text alignment, by learning design knowledge from datasets of layered designs paired with design intentions. However, one of the critical obstacles that hamper further progress in this emerging area is \textit{data scarcity}. While text-to-image generation has been greatly advanced by the availability of large-scale public multimodal datasets (e.g., LAION-5B~\cite{schuhmann2022laion5bopenlargescaledataset} contains more than 5 billion image-text pairs), the amount of publicly available high-quality layered graphic designs are rather limited\textemdash some recent public graphic design datasets, such as Crello~\cite{yamaguchi2021canvasvae}, comprise only tens of thousands of samples. Collecting massive amounts of layered graphic designs, along with design intention annotations, can be prohibitively expensive. In view of this, we ask: \textit{how can we efficiently leverage the limited data to learn high-performance text-to-design models?}

Graphic design necessitates various kinds of knowledge, such as image creation, color selection, layout and typography. Prior studies have shown that recent large language models (LLMs) and text-to-image (T2I) models inherently possess some of the knowledge required for design generation, thanks to their vast amounts of pre-training data from diverse domains: pre-trained LLMs exhibit layout expertise, creating high-quality layouts through in-context learning~\cite{lin2024layoutprompter}; T2I models have strong image and color priors, generating highly aesthetic images and harmonious color combinations~\cite{jia2023cole,inoue2024opencole}.

Inspired by these observations, we propose a \textit{data-efficient} framework for text-to-design generation, namely \textbf{Pr}ior-\textbf{i}nformed \textbf{De}sign, or \textit{PriDe} for short. The underlying idea of PriDe is to directly leverage readily available multimodal knowledge (e.g., on image, color and layout) from two \textit{frozen} pre-trained models\textemdash a LLM and a T2I model,
and just learn the remaining knowledge necessary for design generation from limited graphic design data.
Our PriDe adopts a two-stage procedure, where we first train a variational autoencoder (VAE) to project designs into continuous latent representations and then train a generative model over the latent space. To fully capitalize on the pre-trained priors, the generative model is constructed based on two core designs: \textit{residual generative modeling} and \textit{decoupled prior conditioning}.
First, we refrain from learning a distribution of designs directly and instead build a generative model of \textit{design residuals}. The residual is between a target design and a prior design created from the pre-trained models, which can be viewed as a preliminary version of the target design. In this way, a design can be generated by simply adding a sampled residual to a prior design. Such residual generative modeling scheme can help ease the optimization of the model as it learns only shifts from prior designs, without the need to learn target design generation from scratch. Second, to condition our residual generative model on prior designs, we decouple multimodal knowledge from them, and propose a decoupled masked cross-attention mechanism to inject the knowledge into the model, which can enhance internal model tokens of different types with distinct types of external prior knowledge.   
The combination of two designs allows us to train a powerful text-to-design model with a limited amount of layered design data.

We conduct experiments on a public graphic design dataset, comparing our method with both open-source academic approaches and state-of-the-art commercial systems. The results show that our method achieves generation quality improvement, compared to the existing open alternatives. Furthermore, our method performs 
better than the proprietary systems, 
although having seen only 10K layered designs
during training. We also provide empirical evidence showing that our method is able to maintain reasonable generation performance given a smaller number of training examples, 
which confirms its excellent data efficiency.

In summary, this paper makes the following contributions:
\begin{itemize}
    \item We make the first attempt to investigate data efficiency in the graphic design generation field, and introduce a novel prior-informed generative paradigm as a promising means of tackling data scarcity in the field.
    \item We present a data-efficient framework for text-to-design generation, which leverages two frozen pre-trained large models, a LLM and a T2I model, 
    to achieve high generation quality while using limited graphic design data
    \item We make full use of the pre-trained multimodal priors by introducing two core designs in our generative model: (1) generative modeling of design residuals; (2) prior conditioning through multimodal knowledge decoupling.      
\end{itemize} 

\section{Related Work}

\subsection{Graphic Layout Generation}
Layout generation, which determines the categories, positions and sizes of design elements on a canvas, is one of the most widely studied research topics in the field of graphic design generation. Various generative modeling frameworks have been explored to learn layout distributions, including Generative Adversarial Network (GAN)~\cite{li2019layoutgan}, Variational Autoencoder (VAE)~\cite{jyothi2019layoutvae}, Autoregressive Transformer~\cite{gupta2021layouttransformer}, Diffusion Model~\cite{zhang2023layoutdiffusion,inoue2023layoutdm}, and Flow Matching~\cite{guerreiro2024layoutflow}. There is also a line of research on conditional layout generation, which aims to generate layouts from input conditions of various forms, such as user-specified constraints on element attributes and inter-element relationships~\cite{Kikuchi2021,kikuchi2021constrained,kong2022blt,jiang2023layoutformer++} and input background images~\cite{horita2024retrieval,zhou2022composition,zheng2019content}.

The versatility of large language models (LLMs) in a variety of tasks has motivated recent research to leverage LLMs for graphic layout generation that is often formulated as a sequence prediction problem~\cite{feng2024layoutgpt, lin2024layoutprompter,tang2023layoutnuwa,seol2024posterllama}. Findings in prior studies~\cite{feng2024layoutgpt, lin2024layoutprompter} have shown that pre-trained LLMs have inherent layout design abilities, and can perform layout generation by being prompted with a few task-specific in-context examples (input-output demonstrations), \textit{without any parameter update}. Inspired by this, we prompt \textit{frozen} pre-trained LLMs to activate their layout-related prior, which is then leveraged for graphic design generation.

\subsection{Text-to-Image Generation}
Text-to-image (T2I) generation, which generates high-fidelity and diverse images from input text prompts, has seen an enormous leap in recent years. T2I models of increasingly larger scales and capabilities have emerged to continuously push the state-of-the-art in visual quality and prompt adherence. For example, Stable Diffusion (SD)~\cite{rombach2022high} and SDXL~\cite{podell2023sdxl} are latent diffusion models, which trains a diffusion model with a convolutional U-Net backbone in a lower-dimensional latent space, instead of pixel space, to significantly reduce computational cost. Diffusion Transformer (DiT)~\cite{peebles2023scalable} replaces the traditional U-Net backbone with a Transformer architecture, achieving great scaling behaviors. SD 3~\cite{esser2024scaling} further boosts generation performance by using a Multimodal Diffusion Transformer (MM-DiT) architecture and a flow matching objective. Recent T2I models, such as FLUX~\cite{blackforestlabs2024flux} and Nano Banana~\cite{sharon2025nanobanana}, have demonstrated unprecedented abilities to synthesize high-fidelity images following natural language instructions.

Some efforts have been made to leverage recent advances in T2I generation to generate graphic designs~\cite{chen2025postercraft,zhang2025creatidesign,wang2025designdiffusion}, by fine-tuning pre-trained T2I models on graphic design images. One notable shortcoming of these methods is that output designs are single-layer raster images, and thus lack editability. Our method also seeks to harness the strong capabilities of pre-trained T2I models. However, different from the aforementioned works, we \textit{freeze} the pre-trained model weights, and use the models to supply rich design-related prior, rather than generating complete designs directly.  

\subsection{Graphic Design Generation}
Graphic designs are created in a layered representation, where individual elements (e.g., images, texts, embellishments) are at separate layers so that element-level editing is naturally supported. Several approaches have been proposed for unconditional generation of layered graphic designs~\cite{yamaguchi2021canvasvae,yang2025order}. Recently, there has been an emergent interest in building text-to-design models that create layered designs from design intentions expressed in text. So far, different text-to-design generative paradigms have been explored. For instance, COLE~\cite{jia2023cole} and OpenCOLE~\cite{inoue2024opencole} construct modular systems that combine different modules to produce a cohesive output, where each module is tailored for one sub-task (e.g., design plan generation, image generation, typography generation). ART~\cite{pu2025art} casts layered graphic design as a multi-layer transparent image generation problem and addresses it with a latent generative model that simultaneously generates all the layers. Several methods~\cite{suzuki2025layerd,chen2025accordion} employ a generate-and-decompose strategy, where a text-to-image model is used to create a raster design image, which is then decomposed into layers. IGD~\cite{qu2025igd} formulates layered design generation as multimodal creation and trains a multimodal large language model (MLLM) with image generation abilities to generate interleaved image-text documents representing output designs.

The generative knowledge that the existing models gain stems mainly from layered graphic design data that they have observed during training\textemdash some of them are trained from scratch; others fine-tune pre-trained models (e.g., T2I models, LLMs and MLLMs), which would hurt the pre-trained knowledge due to potential catastrophic forgetting. As a result, their performance will be largely restricted by the limited scale of training data. In contrast, our method keeps the pre-trained models \textit{frozen} to retain their vast design-relevant knowledge, and only trains a lightweight generator that can effectively leverage such knowledge. This enables our method to learn much more efficiently from limited layered design data, compared to the prior methods.

\section{Method}

Our end goal is to learn a generative model $p(\mathbf{x}|y)$ of layered graphic designs $\mathbf{x}$ given textual design intentions $y$. We aim for data efficiency, which allows us to train a powerful design generator with limited design data. For this, we propose a framework, namely \textit{PriDe}, whose core idea is to leverage vast multimodal priors from pre-trained frozen large language models and text-to-image (T2I) models. Our framework adopts a latent generative modeling framework, similar to latent diffusion models~\cite{rombach2022high}, which consists of two stages: first, a variational autoencoder, \textit{DesignVAE} (Section \ref{sec:design_vae}), is learned to project layered designs into a continuous latent space; second, a generative model of latent representations is learned. To generate a target design, we sample a latent from the generative model and then decode it back to the design space. To fully harness the pre-trained knowledge, we propose two novel mechanisms: \textit{residual generative modeling} (Section \ref{sec:residual}) and \textit{decoupled prior conditioning} (Section \ref{sec:prior_condition}).

\subsection{DesignVAE}
\label{sec:design_vae}

\subsubsection{Design Representation}
\label{sec:representation}
Following prior work \cite{yang2025order}, we represent a layered graphic design, consisting of a canvas and a set of $N$ elements, as $\textbf{x} = \{\mathbf{v}, \textbf{x}_1, \textbf{x}_2, \dots, \textbf{x}_N\}$, where the canvas $\mathbf{v}$ is specified by its aspect ratio $a$, and each element $\textbf{x}_i$ is described by a set of attributes. We consider four types of design elements, including image, text, SVG and background. A text element is represented as $(c, x, y, w, h, r, z, f_f, f_s, f_c)$, where $c$ is the element type, $(x, y, w, h)$ denotes the bounding box with center position $(x, y)$ and spatial size $(w, h)$, $r$ is the rotation, $z$ is the z-order, $(f_f, f_s, f_c)$ denotes typography attributes (font family, font size, font color). 
An image or background element is represented as $(c, x, y, w, h, r, z, \mathbf{u})$, 
where $\mathbf{u}$
is its compact and expressive visual representation, which is a sequence of (1 + 16 $\times$ 16) 
output embeddings
from the penultimate layer of pre-trained OpenCLIP image encoder~\cite{radford2021learning,laion2022openclipvith}. A SVG element is represented in the same way as an image element, but its $\mathbf{u}$ is the concatenation of two embeddings that capture geometry and appearance information, respectively. The geometry embedding is obtained by encoding individual paths in the SVG using the path-level encoder of the pre-trained SVG VAE~~\cite{wu2025chat2svg} and aggregating the resulting path embeddings into a holistic embedding, and the appearance embedding is a feature vector containing a low-resolution 4-channel image (with 3 channels for a premultiplied image and 1 channel for alpha values) 
and some global color statistics. 
We further quantize each of the attributes $(a, x, y, w, h, r,  f_s, f_c)$ into discrete bins. 

\subsubsection{Architecture and Training}
DesignVAE has an encoder $\mathcal{E}_{\text{design}}$ that maps a layered graphic design $\mathbf{x}$ into a latent representation $\mathbf{z} = \mathcal{E}_{\text{design}}(\mathbf{x})$, and a decoder $\mathcal{D}_{\text{design}}$ that reconstructs $\mathbf{x}$ from $\mathbf{z}$: $\hat{\mathbf{x}} = \mathcal{D}_{\text{design}}(\mathbf{z})$. 

\textit{Encoder.}
The encoder has three separate branches that process discrete attributes, continuous image embeddings, continuous SVG embeddings, respectively. In the discrete attribute branch, the discrete attributes in $\mathbf{x}$ are first converted into a sequence of tokens (embeddings). Specifically, for each design element, each of the discrete bounding box parameters $(x, y, w, h)$ is independently encoded via a embedding layer, and the resulting embeddings are concatenated 
and fed into a linear projection layer to obtain a single bounding box token. Each of the remaining discrete attributes $(a, r, z, f_f, f_s, f_c)$ is directly projected through an attribute-specific embedding layer. For each of the resulting tokens, two learnable embeddings are further added to it: an element embedding (indicating which element the token belongs to); an attribute embedding (indicating the attribute the token represents). The obtained tokens of all the elements are then combined into a single sequence and processed by a series of 10
Transformer encoder blocks, producing a sequence of output tokens. Finally, each output token is fed into two MLPs to predict a mean vector and a log-variance vector that parameterize a diagonal Gaussian posterior $q(\mathbf{z}_k|\mathbf{x})$.

In the image branch, the visual representation $\mathbf{u}$ of each image or background element\textemdash (1 + 16 $\times$ 16) embeddings\textemdash is first compressed into (1 + 8 $\times$ 8) tokens, by applying an MLP to the [CLS] token embedding and applying a stack of convolutional layers 
to the spatial grid of 16 $\times$ 16 embeddings. Then, patch position embeddings are added to the 8 $\times$ 8 tokens to indicate their positions in the image, followed by adding a learnable element embedding and a learnable attribute element to each of the 65 tokens. Finally, each of the resulting tokens is passed through two MLPs to output a mean vector and a log-variance vector. The SVG branch maps the $\mathbf{u}$ of each SVG element into a token using a MLP, with attribute and element embeddings added, and use two MLPs for mean and log-variance predictions conditioned on the token.     

\textit{Decoder.}
To reconstruct $\mathbf{x}$, we obtain a latent representation $\mathbf{z} = (\mathbf{z}_1, \mathbf{z}_2, \dots, \mathbf{z}_S)^\mathrm{T} \in \mathbb{R}^{S \times D_z}$ (a sequence of $S$ tokens of dimensionality $D_z = 256$) by sampling from the posterior distributions output by the encoder, $q(\mathbf{z}_k|\mathbf{x})$, $k = 1, 2, \dots, S$, and then feed $\mathbf{z}$ into the decoder. Like the encoder, the decoder has three separate branches. The discrete attribute branch first processes the input tokens for discrete attributes with a stack of 10
Transformer encoder block. Then, each output token from the last block is transformed into class logits by a MLP. 
The image branch reconstructs the full visual representation of each image\textemdash (1 $+$ 16 $\times$ 16) tokens\textemdash from the input (1 $+$ 8 $\times$ 8) visual tokens for the image with a MLP (applied to 1 [CLS] token) and a stack of convolutional layers with upsampling operations 
(applied to 8 $\times$ 8 tokens). The SVG branch uses a MLP to reconstruct the visual representation of each SVG.

\textit{Loss function.} DesignVAE is trained by minimizing a loss function:
\begin{align}
\mathcal{L} = \mathcal{L}_\text{reconstruct} + \gamma\mathcal{L}_\text{KL} + \lambda\mathcal{L}_\text{align},   
\end{align}
where $\gamma = 2 \times 10^{-5}$ and $\lambda = 1.0$. The reconstruction term $\mathcal{L}_\text{reconstruct}$ measures the discrepancy between the reconstructed and original design attributes, where a cross-entropy loss is applied to a discrete attribute and, for a continuous embedding, we use a loss that combines mean squared error (MSE) and negative cosine similarity. 
The KL term $\mathcal{L}_\text{KL}$ regularizes the latent space by pushing the posterior distributions $q(\mathbf{z}_k|\mathbf{x})$ close to a prior distribution (unit Gaussian). $\mathcal{L}_\text{align}$ aligns the conditional tokens of IP-Adapter Plus that are computed from the reconstructed and original image embeddings, $\hat{\mathbf{u}}$ and $\mathbf{u}$, to improve the quality of generated raster images during design rendering. Specifically, for each image element, $\hat{\mathbf{u}}$ and $\mathbf{u}$ are first fed into the projector $\Phi$ of IP-Adapter Plus, which compresses a large number of image embeddings into a small number of conditional tokens that are injected into the image generation model,
to obtain two sequences of 16 conditional tokens $\Phi(\hat{\mathbf{u}})$ and $\Phi(\mathbf{u})$. Then, a $L2$ loss between $\Phi(\hat{\mathbf{u}})$ and $\Phi(\mathbf{u})$ is computed.

\begin{figure*}
    \centering
    \includegraphics[width=\textwidth]{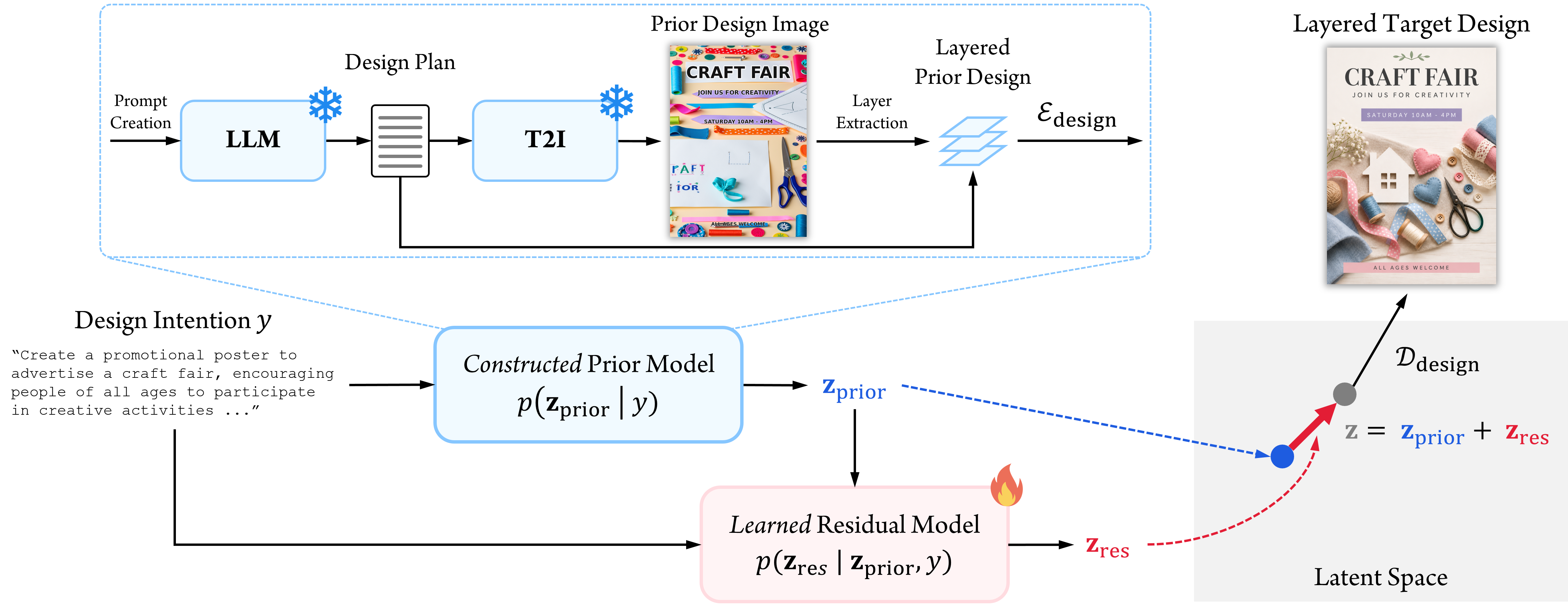}
    \caption{Residual generative learning. Our framework operates in a latent space of designs learned by a VAE with an encoder $\mathcal{E}_{\text{design}}$ and a decoder $\mathcal{D}_{\text{design}}$. It consists of two core components, a prior model and a residual model. The prior model $p(\mathbf{z}_\text{prior}|y)$ is directly \textit{constructed} using two frozen pre-trained models (a LLM and a T2I) to generate prior latents $\mathbf{z}_\text{prior}$ from input design intentions $y$. Only the residual model $p(\mathbf{z}_\text{res}|\mathbf{z}_\text{prior}, y)$ is 
    \textit{learned} from graphic design data, modeling a distribution over residual latents $\mathbf{z}_\text{res}$ conditioned on $\mathbf{z}_\text{prior}$ and $y$. To generate a target design, We adjust a generated $\mathbf{z}_\text{prior}$ by a sampled $\mathbf{z}_\text{res}$, and decode the resulting latent $\mathbf{z} = \mathbf{z}_\text{prior} + \mathbf{z}_\text{res}$ back to the layered design space with $\mathcal{D}_{\text{design}}$.}
    \Description{A frozen LLM and text-to-image model construct a prior design and its latent. A learned residual model predicts a correction conditioned on the prior and design intention; the prior and residual latents are added and decoded into the final design.}
    \label{fig:residual_generative_learning}
\end{figure*}

\subsection{Residual Generative Modeling}
\label{sec:residual}

After building a continuous latent space of designs with the learned DesignVAE, we aim to train a generative model operating in the latent space, from which latents $\mathbf{z}$ can be sampled and decoded into design samples. To this end, one straightforward approach is to learn a distribution $p(\mathbf{z}|y)$ over \textit{target latents} $\mathbf{z}$ directly as in traditional latent diffusion models~\cite{rombach2022high}. However, direct learning of $p(\mathbf{z}|y)$ can be difficult given its high-dimensional and complex nature, especially when a limited number of training examples are available. To address this challenge, we propose modeling a distribution over \textit{residual latents} $\mathbf{z}_\text{res}$ that are defined relative to \textit{prior latents} $\mathbf{z}_\text{prior}$:
\begin{equation}
\label{eq:residual}
    \mathbf{z}_\text{res} = \mathbf{z} - \mathbf{z}_\text{prior}. 
\end{equation}

The residual generative modeling paradigm (as illustrated in Figure \ref{fig:residual_generative_learning}) is realized using two components:
\begin{itemize}
    \item A \textit{prior model} $p(\mathbf{z}_\text{prior}|y)$ that generates prior latents $\mathbf{z}_\text{prior}$, representing design drafts that need further refinement, from input design intentions $y$.
    \item A \textit{residual model} $p(\mathbf{z}_\text{res}|\mathbf{z}_\text{prior}, y)$ that produces residual latents $\mathbf{z}_\text{res}$, representing refinement to the design drafts,  conditioned on prior latents $\mathbf{z}_\text{prior}$ and input design intentions $y$.  
\end{itemize}
Putting the two components together yields a generative model of $\mathbf{z}$. Particularly, to sample $z$, we first sample $\mathbf{z}_\text{prior}$ from the prior model, and then sample $\mathbf{z}_\text{res}$ using the residual model. Finally, the sampled $\mathbf{z}_\text{prior}$ and $\mathbf{z}_\text{res}$ are added to obtain $\mathbf{z}$ (Equation \ref{eq:residual}).

We leverage a pre-trained T2I model and a LLM to directly \textit{construct} $p(\mathbf{z}_\text{prior}|y)$ without any training, and only \textit{learn} $p(\mathbf{z}_\text{res}|\mathbf{z}_\text{prior}, y)$ from design samples. This design has a notable advantage of utilizing readily available design-related priors in the pre-trained models to ease the learning of the generative model, since what the model needs to learn now is just deviation from prior latents. 

\subsubsection{Constructing the Prior Model}
\label{sec:prior_model}
Our method for constructing the prior model $p(\mathbf{z}_\text{prior}|y)$ is based on a LLM and a T2I model, consisting of three stages: (1) \textit{design plan generation} where a detailed plan to instruct the generation of a design is created using a LLM; (2) \textit{prior design generation} where a design image is generated by a T2I model based on the design plan and converted into a layered representation; (3) \textit{prior latent creation} where the generated layered design is encoded into a latent representation.

\textit{Design plan generation.} In this stage, based on the input design intention $y$, we first create a text prompt $\mathcal{T}_\text{plan}$, which is used to instruct a LLM~\cite{qwen2026qwen38} to generate a design plan $\mathcal{P} = \operatorname{LLM} (\mathcal{T}_\text{plan})$ in JSON format, which encompasses the canvas size and a list of design elements sorted in z-order. Each element has a set of attributes including category, bounding box parameters, rotation. For an image or SVG element, there is a caption describing its visual content; for a text element, its text content is included, along with typography attributes: font family, font size, font color. 
When training the residual model, for each target design in the training set, we need to create a design plan (for generating its corresponding design draft). For this, we include some information about the target design\textemdash the number of elements and element categories\textemdash into the LLM's input, to constrain the output plan (and thus the design draft) so that it has the same element count and categories as the target design. See the supplementary material for an example of the LLM's input prompt. 

\textit{Prior design generation.}
This stage generates the raster image of a \textit{prior design}, $I_\text{prior} = \operatorname{T2I}(\mathcal{P})$, which represents a design draft, from the design plan $\mathcal{P}$, with a pre-trained layout-grounded T2I model~\cite{li2026occlusionformer}. The T2I model, built on FLUX.1-dev~\cite{blackforestlabs2024flux}, has three inputs: 1) a layout specifying the bounding box coordinates and z-order of each design element, which can be obtained from $\mathcal{P}$ directly; 2) element-specific local text description, where an image or SVG element uses its category and caption in $\mathcal{P}$ (e.g., \textit{``a charming, colorful cartoon illustration of three affectionate cats grouped closely together''}), 
and a text element uses its text content in $\mathcal{P}$;
3) a global text description that combines the input design intention with the captions of all the image and SVG elements in $\mathcal{P}$. 
Then, a layer decomposition model~\cite{wang2026reveallayer} is used to decompose the image $I_\text{prior}$ into separate layers, conditioned on the bounding box of each element in the design plan$\mathcal{P}$. 
Finally, combining the extracted (image, SVG, background) layers with the layout and typography information from the design plan $\mathcal{P}$ 
gives rise to a \textit{layered} graphic design $\mathbf{x}_\text{prior}$.

\textit{Prior latent creation.} In this stage, we convert $\mathbf{x}_\text{prior}$ into the representation introduced in Section \ref{sec:representation}, and encode it into a prior latent $\mathbf{z}_
\text{prior}$ using the encoder $\mathcal{E}_\text{design}$ of DesignVAE: $\mathbf{z}_
\text{prior} = \mathcal{E}_\text{design}(\mathbf{x}_\text{prior})$. For each SVG element in $\mathbf{x}_\text{prior}$, we convert its raster image into SVG format using VTracer~\cite{pun2020vtracer},
before computing its embedding in the design representation.

Note that the text contents of the text elements in the design plan are not used for generating $\mathbf{z}_\text{prior}$. They are only used for rendering the generated \textit{target} design ($\mathcal{D_\text{design}}(\mathbf{z})$) at inference time.

\subsubsection{Learning the Residual Model}
\label{sec:res_model}
To learn the residual model $p(\mathbf{z}_\text{res}|\mathbf{z}_\text{prior}, y)$, we train a \textit{generator}, which is a flow matching model~\cite{lipman2022flow} 
that moves samples from a noise distribution $p(\mathbf{z}_0)$ to the target distribution $p(\mathbf{z}_\text{res}|\mathbf{z}_\text{prior}, y)$ using continuous flow paths. The flow matching model learns a velocity field that tells how to move a sample from $p(\mathbf{z}_0)$ to $p(\mathbf{z}_\text{res}|\mathbf{z}_\text{prior}, y)$. Following the rectified flow matching formulation~\cite{esser2024scaling}, we use a linear path between noise $\mathbf{z}_0 \sim \mathcal{N}(\mathbf{0}, \mathbf{I})$ and data $\mathbf{z}_\text{res} \sim p(\mathbf{z}_\text{res}|\mathbf{z}_\text{prior}, y)$: $\mathbf{z}_t = (1 - t)\mathbf{z}_0 + t\mathbf{z}_\text{res}$, where $t \sim \mathcal{U}[0,1]$. The model $v_\theta(\mathbf{z}_t,\mathbf{z}_\text{prior}, y, t)$ is trained to predict the target velocity vector $\mathbf{z}_\text{res} - \mathbf{z}_0$ along the path by minimizing the following objective:
\begin{equation}
\label{eq:fm}
    \mathcal{L}_{\mathrm{FM}} = \mathbb{E}_{t, \mathbf{z}_0, \mathbf{z}_\text{res}, \mathbf{z}_\text{prior}, y} \left\|v_\theta(\mathbf{z}_t, \mathbf{z}_\text{prior}, y, t) -(\mathbf{z}_\text{res} - \mathbf{z}_0)\right\|_2^2.
\end{equation}
During training, a design $\mathbf{x}$ in the training dataset is encoded into a target latent $\mathbf{z} = \mathcal{E}_\text{design}(\mathbf{x})$, and its corresponding prior latent $\mathbf{z}_\text{prior}$ is obtained using the prior model (Section \ref{sec:prior_model}). The residual latent is then obtained as $\mathbf{z}_\text{res} = \mathbf{z} - \mathbf{z}_\text{prior}$. We further normalize $\mathbf{z}_\text{res} \in \mathbb{R}^{S \times D_z}$ by dividing it by channel-wise standard deviations $\boldsymbol{\sigma}_r \in \mathbb{R}^{D_z}$ that are computed across the entire training dataset~\cite{ioffe2015batch,wang2021data}. 
The normalized $\mathbf{z}_\text{res}$ is then used to compute $\mathbf{z}_t$. At inference time, to sample a residual latent $\mathbf{z}_\text{res}$, we start with a noise sample $\mathbf{z}_0 \sim \mathcal{N}(\mathbf{0}, \mathbf{I})$, and use the predicted velocity field $v_\theta(\mathbf{z}_t, \mathbf{z}_\text{prior}, y, t)$ to move the sample towards the target distribution in a number of steps, resulting in a normalized residual latent $\tilde{\mathbf{z}}_\text{res}$. Then, we multiply $\tilde{\mathbf{z}}_\text{res}$ by $\boldsymbol{\sigma}_r$ 
to obtain $\mathbf{z}_\text{res}$.

The architecture of the velocity prediction network is built using a stack of 16
DiT blocks~\cite{peebles2023scalable}. To incorporate $\mathbf{z}_\text{prior}$ into the network, we normalize it using $\boldsymbol{\sigma}_r$ as $\tilde{\mathbf{z}}_\text{prior}$, and combine $\tilde{\mathbf{z}}_\text{prior}$ with $\mathbf{z}_t$: 
\begin{equation}
\label{eq:z_prior_input}
    \mathbf{z}_c = \mathbf{W}_t \mathbf{z}_t + \mathbf{W}_p \tilde{\mathbf{z}}_\text{prior},
\end{equation}
where $\mathbf{W}_t$ and $\mathbf{W}_p$ are learnable projection matrices. After applying learnable element and attribute embeddings to $\mathbf{z}_c$, we obtain the input tokens $\mathbf{z}_\text{in}$ to the DiT blocks. To condition the network on the input design intention $y$, we extract its text embeddings using the pre-trained text encoder of the CLIP model~\cite{radford2021learning} and add it to the timestep embedding.

\begin{figure}
    \centering
    \includegraphics[width=0.45\textwidth]{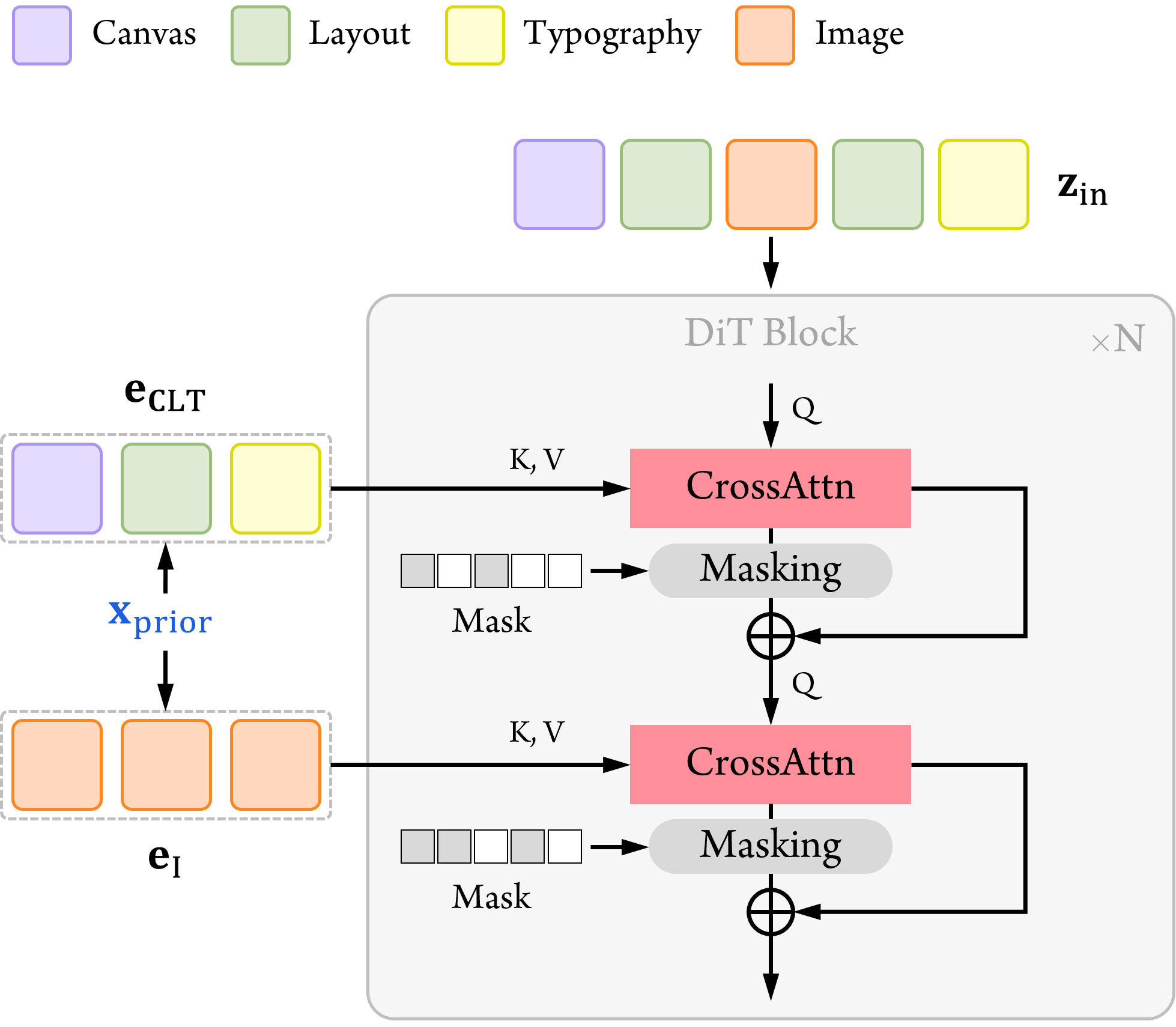}
    \caption{Decoupled prior conditioning. The network of our residual model is built using a stack of DiT blocks. 
    To augment the model with knowledge from the layered prior design $\mathbf{x}_\text{prior}$, we extract multimodal tokens from $\mathbf{x}_\text{prior}$ and split them
    into two token groups of different modalities: $\mathbf{e}_\text{CLT}$ captures information on canvas, layout and typography; $\mathbf{e}_\text{I}$ encodes information on image. Two independent cross-attention layers are inserted in every other DiT block, which incorporate information from $\mathbf{e}_\text{CLT}$ and $\mathbf{e}_\text{I}$ into the model, respectively. We apply masking to the cross-attention outputs according to pre-defined masks (with gray masked positions and white unmasked positions) to control which subset of tokens within the network is enhanced by which information in $\mathbf{e}_\text{CLT}$ and $\mathbf{e}_\text{I}$.}
    \Description{Two groups of prior-design features provide keys and values to separate cross-attention layers in a DiT block. The canvas, layout, and typography branch and the image branch each apply a slot mask before their outputs are added to the generator tokens.}
    \label{fig:decoupled_prior_conditioning}
\end{figure}

\subsection{Decoupled Prior Conditioning}
\label{sec:prior_condition}
To further mitigate the learning burden of the generator, we condition it on multimodal priors from the LLM and T2I model through attention-based embedding injection. We observe that the layered prior design $\mathbf{x}_\text{prior}$ generated by the combination of the pre-trained LLM and T2I model (Section \ref{sec:prior_model}) encompasses prior information on design structure and appearance that stems from the two pre-trained models. As a result, we extract multimodal tokens (embeddings) from $\mathbf{x}_\text{prior}$ and inject them into the velocity prediction network of the generator through cross-attention, in order to augment the generator with the external knowledge.

Since the extracted tokens from $\mathbf{x}_\text{prior}$ contain knowledge in different modalities, we opt to decouple them into different groups, and process different token groups separately. In particular, we take the layout and typography attributes of all the elements as well as the canvas aspect ratio from $\mathbf{x}_\text{prior}$, and encode them into a sequence of tokens $\mathbf{e}_\text{CLT}$ using the discrete attribute branch in the DesignVAE's encoder, where the tokens just before the Transformer encoder blocks are used as $\mathbf{e}_\text{CLT}$. 
For each image or background element, we compress the visual representation of its raster image, (1 $+$ 16 $\times$ 16) output embeddings from OpenCLIP (Section \ref{sec:representation}), into (1 $+$ 8 $\times$ 8) tokens as in the image branch of DesignVAE's encoder. 
For each SVG element, we use its visual representation, the combination of geometry and appearance embeddings (Section \ref{sec:representation}), as a token. The tokens of all the image, background, SVG elements are finally combined into a single sequence of tokens $\mathbf{e}_\text{I}$. 
Note that, compared with compressed $\mathbf{z}_\text{prior}$ where information of different tokens is mixed (due to the use of the Transformer encoder blocks), $\mathbf{e}_\text{CLT}$ and $\mathbf{e}_\text{I}$ are of higher dimensionality and better maintain the distinctive features of individual tokens, thereby carrying richer and finer-grained prior information. 

The input sequence of the velocity prediction network, $\mathbf{z}_{\text{in}}$, comprises tokens of different types: a \textit{canvas} token, \textit{layout} tokens (associated with category, bounding box, rotation, z-order), \textit{typography} tokens (associated with font family, font size, font color), and \textit{image} tokens (associated with visual representations for image, background and SVG elements). Intuitively, when $\mathbf{e}_\text{CLT}$ and $\mathbf{e}_\text{I}$ are integrated into the network, the internal tokens of \textit{a particular type} in the network should be enhanced by the most useful information from $\mathbf{e}_\text{CLT}$ and $\mathbf{e}_\text{I}$, while avoiding interference from irrelevant information. For example, internal layout tokens are expected to interact with $\mathbf{e}_\text{CLT}$ to gain layout-related knowledge from it, while appearance information in $\mathbf{e}_\text{I}$ is not helpful for them. To embody this intuition, we propose a \textit{decoupled masked cross-attention} mechanism (Figure \ref{fig:decoupled_prior_conditioning}): two \textit{independent}, sequentially executed cross-attention layers (with skip connections) are added in a DiT block to handle $\mathbf{e}_\text{CLT}$ and $\mathbf{e}_\text{I}$ separately; the cross-attention outputs are \textit{masked} to control which subset of internal tokens are updated. The two cross-attention layers are added in every other DiT block, and are inserted between the self-attention layer and feedforward network in a DiT block. Formally, let $\mathbf{h}$ be a sequence of internal tokens in the network. The two cross-attention layers operate as follows: 
\begin{align}
    \mathbf{h} & = \mathbf{h} + \mathbf{M}_\text{CLT} \odot \operatorname{CrossAttn}(\mathbf{h}, \mathbf{e}_{\text{CLT}}), \\
    \mathbf{h} & = \mathbf{h} + \mathbf{M}_\text{I} \odot \operatorname{CrossAttn}(\mathbf{h}, \mathbf{e}_{\text{I}}),
\end{align}
where $\mathbf{M}_\text{I}$ and $\mathbf{M}_\text{CLT}$ are binary masks.  In $\mathbf{M}_\text{CLT}$, only layout and typography token positions are set to 1. $\mathbf{M}_\text{I}$ uses 1 for image token positions and typography token positions (because image appearance can affect text styling parameters in a design) and 0 elsewhere.

\subsection{Design Generation and Rendering}

The full design generation pipeline of our method is as follows. First, given an input design intention $y$, the prior model outputs a prior latent $\mathbf{z}_\text{prior}$ along with a design plan $\mathcal{P}$. Then, the residual model generates a residual latent $\mathbf{z}_\text{res}$ conditioned on $\mathbf{z}_\text{prior}$ and $y$. Finally, a design is obtained as $\mathbf{x} = \mathcal{D}_\text{design}(\mathbf{z}_\text{prior} + \mathbf{z}_\text{res})$, with the DesignVAE decoder $\mathcal{D}_\text{design}$. 

The generated $\mathbf{x}$, in the representation introduced in Section \ref{sec:representation}, can be rendered as a complete layered design. To this end, for each image element, we send its generated image embeddings in $\mathbf{x}$ to IP-Adapter Plus~\cite{ye2023ipadaptertextcompatibleimage} to generate a raster image. For each SVG element,  we use its generated SVG embedding in $\mathbf{x}$ to retrieve a SVG from a library of curated SVG assets.
For each text element, we obtain its text content from the design plan $\mathcal{P}$, and stylize the text using the generated typography attributes in $\mathbf{x}$. After determining the canvas size based on the generated canvas aspect ratio in $\mathbf{x}$, we compose all the elements on the canvas according to the layout information $(x, y, w, h, r, z)$ of each element in $\mathbf{x}$.

\section{Experiments}

\subsection{Dataset}

We conduct experiments on the \textit{Crello} dataset~\cite{yamaguchi2021canvasvae}, which contains 23,302 layered design samples in total. For the training split of Crello with 19,479
designs,
we remove designs that can not be rendered because required metadata is missing, such as CSS style, rotation and opacity. We also filter out designs containing more than 12 elements. We construct a training set of 10K designs that are randomly sampled from the 10,162 retained designs.
For validation and testing, we use the official Crello splits with 1,852 and 1,971 designs, respectively.

\subsection{Evaluation Metrics}

Following GOL~\cite{yang2025order}, we report Fr\'{e}chet Inception Distance (FID)~\cite{heusel2017gans} to measure overall sample quality, and adopt Density and Coverage~\cite{naeem2020reliable} 
to gauge sample fidelity and diversity, respectively. In particular, we render generated designs into raster images, and compute \textit{VisFID}, \textit{VisDensity}, \textit{VisCoverage} as in GOL~\cite{yang2025order}.
We generate 
1,971 
samples using the 1,971 input prompts from the test split, and compute the three metrics against the entire training split.
We additionally use \textit{DesignCLIP}~\cite{song2026laderein} (computed on the test split)
to measure how well generated designs match the input design intentions. 
Besides, we use some common metrics in the recent layout generation literature~\cite{inoue2023layoutdm,horita2024retrieval},
including \textit{Alignment}, \textit{Overlap} and \textit{Occlusion}, to evaluate the layout quality of generated designs.

Following COLE~\cite{jia2023cole}, 
we further instruct a vision-language model \textit{VLM} (GPT-5) to evaluate the quality of generated designs on a scale of 1 to 10 from five different aspects.

\subsection{Baselines}

We compare our method against the following methods:
\begin{itemize}
    \item \textit{OpenCOLE}~\cite{inoue2024opencole}. It is an open-source academic method with a cascaded pipeline, where a brief user intention is first converted into a detailed design plan using a LLM, an image layer is then generated using a fine-tuned diffusion model based on the plan, and a text layer is finally generated based on the plan and generated image layer. Its outputs are multi-layer designs. 
    \item \textit{Text-to-image models}. We consider three state-of-the-art text-to-image generation models, \textit{SD 3.5}~\cite{esser2024scaling} (open-source), 
    \textit{DALL$\cdot$E 3}~\cite{betker2023improving} (closed-source)
    \textit{Nano Banana 2}~\cite{raisinghani2026nanobanana2} (closed-source). 
    GPT-4 is used to augment input design intentions into long, detailed prompts that are fed into the T2I models.
    Note that these models can only output raster images, rather than layered representations, which prevents editing elements directly. 
    \item \textit{VLM}. We first use a powerful VLM, Qwen-Image
    ~\cite{wu2025qwenimagetechnicalreport}, 
    to generate a raster design image according to an input design intention, and then use Qwen-Image-Layered~\cite{yin2026qwenimagelayered} 
    to decompose the generated image into layers.
    \item \textit{CanvaGPT}~\cite{canvagpt}. This closed-source commercial online system combines GPT with a library of design templates, generating layered designs from natural language design intentions.
\end{itemize}

\subsection{Qualitative Results}

\begin{figure*}[!h]
  \centering
  \includegraphics[width=\textwidth]{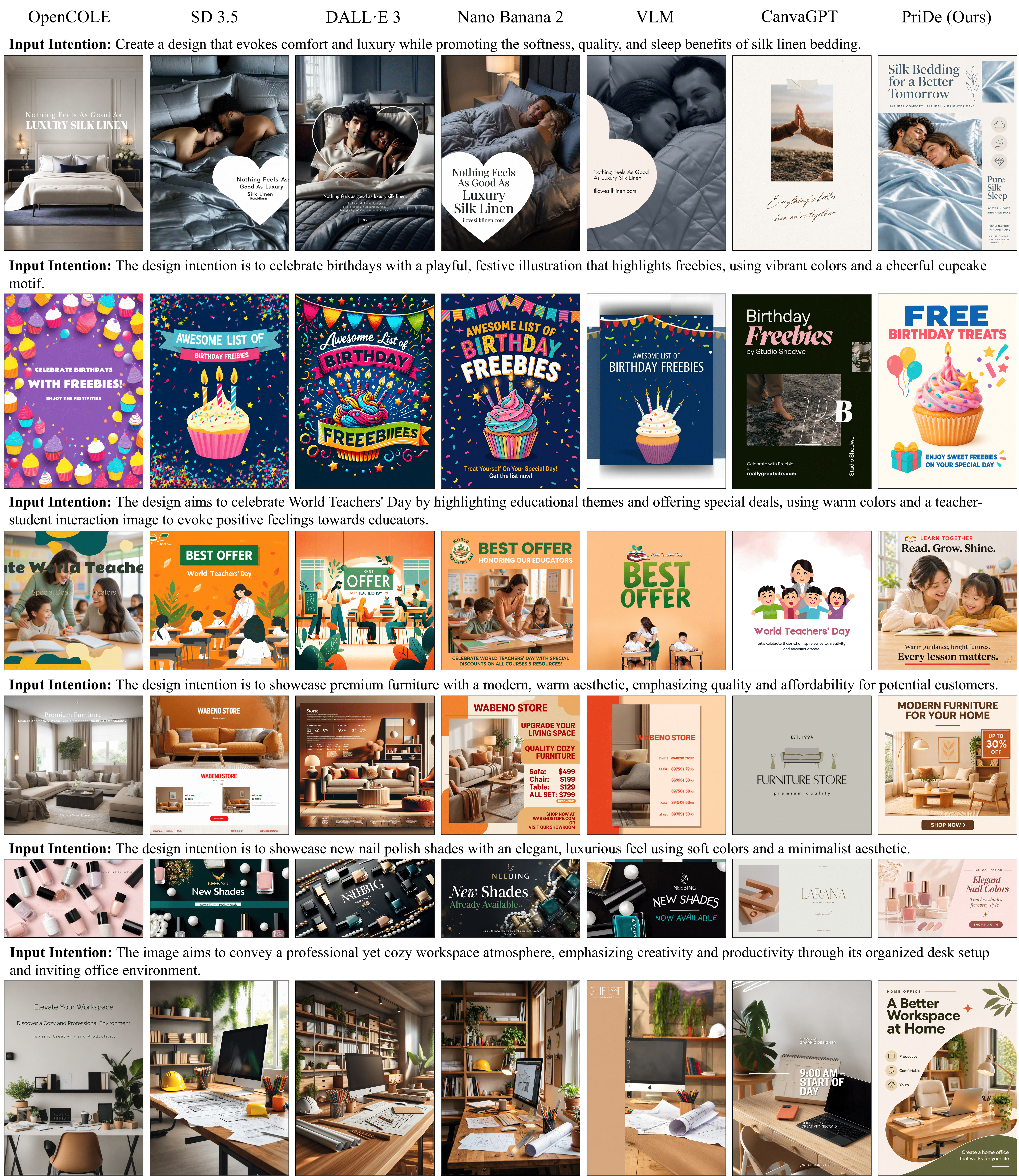}
  \caption{
  Qualitative comparison of different methods. Detailed prompts augmented from the input intentions are input to SD 3.5, DALL$\cdot$E 3 and Nano Banana 2.
  }
  \Description{A six-row, seven-column comparison of design-generation methods on silk linen bedding, laboratory flasks, World Teachers' Day, home furnishings, nail polish, and a creative workspace, from top to bottom. Each row shows the original input intention above the outputs. Columns show OpenCOLE, SD 3.5, DALL-E 3, Nano Banana 2, VLM, CanvaGPT, and PriDe (Ours). The expanded prompts are provided in the supplementary material.}
  \label{fig:qualitative}
\end{figure*}

\begin{figure*}[!h]
  \centering
  \includegraphics[width=\textwidth]{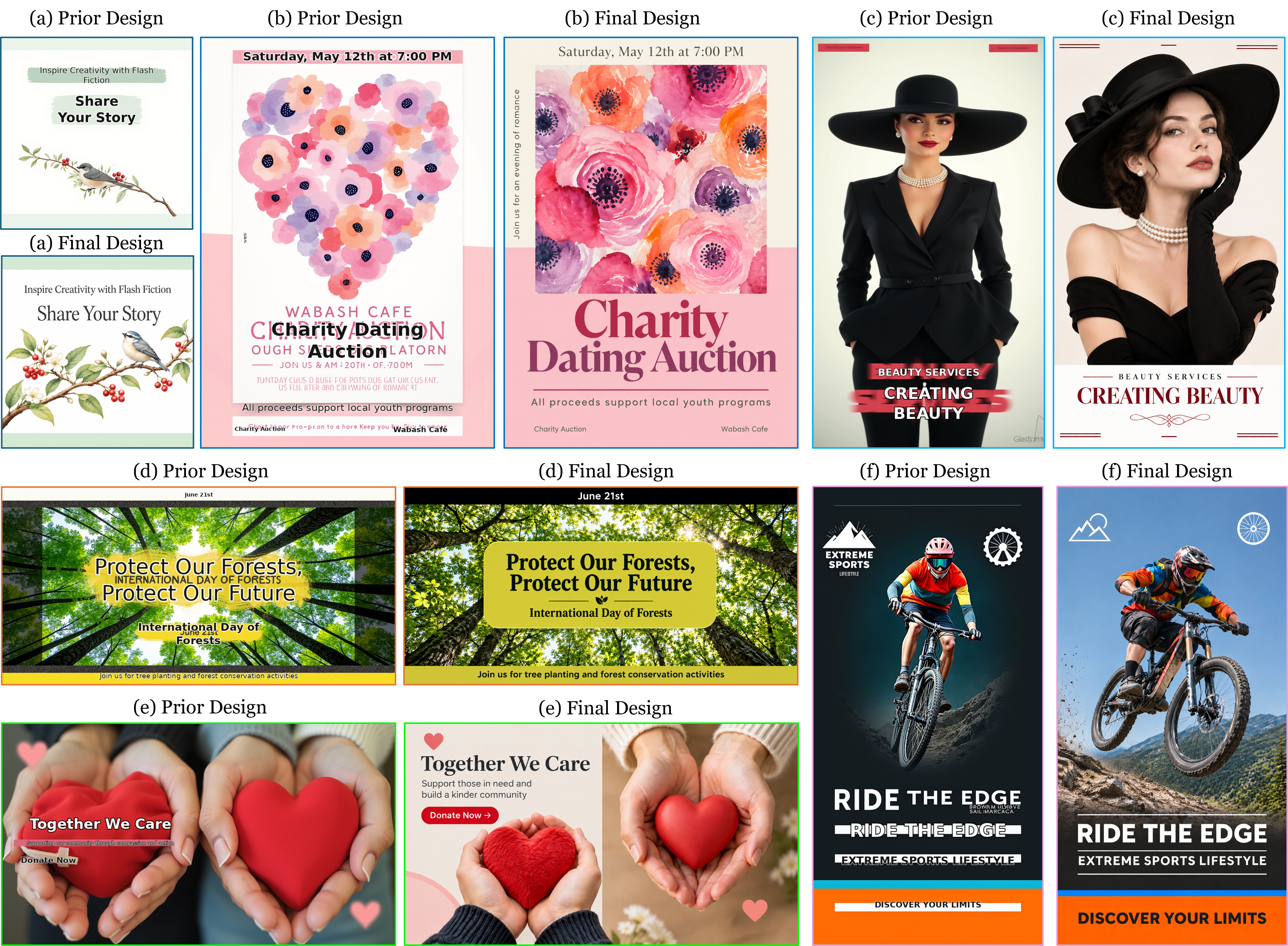}
  \caption{
  Comparison between prior designs and their corresponding final designs refined by using the residual model.
  }
  \Description{Six prior-and-final design pairs labeled (a)--(f). The flash-fiction pair (a) is stacked vertically with the prior above the final design; all other pairs place the prior on the left and the final design on the right. The cases depict (a) flash fiction with a bird and berry-covered branch, (b) a charity dating auction with watercolor flowers, (c) beauty services with a woman in a black hat and pearl jewelry, (d) forest conservation, (e) a community charity campaign with hands holding red hearts, and (f) a mountain bike promotion showing a rider on rugged terrain.}
  \label{fig:prior_versus_final}
\end{figure*}

Figure~\ref{fig:qualitative} visually compares the results of different methods. OpenCOLE suffers from degraded layout quality (e.g., the excessively large text region that goes beyond the canvas boundary in row 3 and tiny texts in row 5) and low text readability due to insufficient contrast between texts and the background (e.g., in row 3 and row 5). SD 3.5 and DALL$\cdot$E 3 are prone to the text rendering problem, causing low-eligibility texts (e.g., in row 4 and 5). Nano Banana 2 often generates designs of high information density, which have a lot of texts but lack clear visual hierarchy (e.g., most texts are of similar size in row 3 and 4). VLM results in visual conflict between elements, e.g., occlusion of important image content by text in row 2 and 6. CanvaGPT tends to produce simple designs with limited diversity (e.g., the design patterns in row 1, 4, 5 look similar) and suffer from low intention alignment (e.g., in row 1). In contrast, our method generates diverse output designs, which are free from text rendering issues, have good typographic hierarchy, inter-element visual harmony and layout quality. Furthermore, our method produce multi-layer designs, which supports direct element-level editing, whereas the text-to-image models output images in pixel format.   

Figure~\ref{fig:prior_versus_final} compares prior designs generated by the prior model with their corresponding final designs obtained by applying the residual model to refine the prior designs. It is evident that prior designs can serve as good starting points, but are still far from high-quality designs, suffering from various issues. The final results improve upon the prior designs on a number of aspects, such as layout, typography, color, image, leading to more visually harmonious and aesthetically pleasing outputs that are better aligned with the input intentions. For example, the prior design in (a) leaves too much empty space in the background, while the final design can make full use of the empty space by adjusting the scales of the texts and image elements. Some prior designs sometimes fail to allocate sufficient space for text placement, causing the main subject to be partially occluded by the texts (e.g., in (c) and (f)). The final designs fix this issue by creating regions of uniform color or low texture that are well suited for placing texts. Furthermore, we find that, in a prior design, texts rendered with the chosen typography attributes usually do not harmonize well with the remaining part of the design (e.g., in (a), (c), (d)). These typography attributes are successfully refined in the final design for noticeably better visual and spatial harmony. In (c), the final design remarkably improves overall color harmony over the prior design, by making the underlay element under the texts and the background image share a similar color. Final designs are also capable of modifying images to boost not only visual attractiveness but also intention alignment: in (e), the background image with repetitive left and right parts in the prior design is replaced by an image with two distinct yet related parts,  
which increases visual interest; in (f), the final design changes the image content from a bicycle running on the ground to a bicycle flying in the air, which makes the design for ``extreme sports'' feel more adventurous.  

See more qualitative results in the supplementary material.

\begin{table*}[t]
  \centering
  \caption{
  Quantitative performance of different methods. The best and second best results are in \textbf{bold} and \underline{underlined}, respectively. The T2I models (SD 3.5, DALL$\cdot$E\,3, Nano Banana 2) output raster images and thus their results on the layout metrics are not available.
  }
  \label{tab:main}
  \setlength{\tabcolsep}{6pt}
  \begin{tabular}{lcccccccc}
    \toprule
    & \multicolumn{4}{c}{Design} & \multicolumn{3}{c}{Layout} \\
    \cmidrule(lr){2-5}\cmidrule(lr){6-8}
    Method
      & VisFID$\downarrow$
      & VisDensity$\uparrow$
      & VisCoverage$\uparrow$
      & DesignCLIP$\uparrow$       & Alignment$\downarrow$
      & Overlap$\downarrow$
      & Occlusion$\downarrow$ \\
    \midrule
    OpenCOLE          & 67.44 & \underline{0.84} & 0.85 & \underline{0.30} & 1.00 & \textbf{3.58} & \underline{4.35} \\
    \midrule
    SD 3.5 & 33.99 & 0.61 & \underline{0.91} & 0.28 & -- & -- & -- \\
    DALL$\cdot$E 3                & 61.73 & 0.50 & 0.81 & 0.30 & -- & -- & -- \\
    Nano Banana 2                     & 43.35 & 0.75 & 0.81 & 0.30 & -- & -- & -- \\
    \midrule
    VLM              & \underline{31.83} & 0.79 & \textbf{0.96} & 0.29 & 0.69 & 52.51 & 14.69 \\
    \midrule
    CanvaGPT       & 47.97 & 0.78 & 0.81 & 0.21 & \underline{0.34} & 73.66 & 9.11 \\
    \midrule
    PriDe (Ours)      & \textbf{30.24} & \textbf{0.89} & \textbf{0.96} & \textbf{0.36} & \textbf{0.30} & \underline{7.42} & \textbf{3.64} \\
    \bottomrule
  \end{tabular}
\end{table*}

\begin{table}[t]
  \centering
  \caption{
  Results of the VLM-based evaluation. GPT-5 is used to assess generated designs across five aspects: (1) design \& layout; (2) content relevance; (3) typography \& color; (4) graphics \& images; (5) innovation.
  }
  \label{tab:gpt5}
  \setlength{\tabcolsep}{6pt}
  \begin{tabular}{lccccccc}
    \toprule
    Method
      & (1)       & (2)       & (3)       & (4)       & (5)       & Average \\
    \midrule
    OpenCOLE          &7.60 &7.40 & 7.16& 8.32&6.64 &7.42 \\
    \midrule
    SD 3.5   & 7.60 & 6.28 & 6.88 & 7.92 & 6.64 & 7.06 \\
    DALL$\cdot$E 3               & 8.60 &6.64 &8.04 &9.00 &7.92 &8.04 \\
    Nano Banana 2                    & 8.76 & 8.44 &8.68 &8.72 &7.02 &8.32 \\
    \midrule
    VLM             &7.64 & 6.52& 6.96 & 7.88& 6.24& 7.05 \\
    \midrule
    CanvaGPT      & 8.80 & 8.56 & 8.68 & 8.60 & 7.00  & 8.33\\
    \midrule
    PriDe (Ours)                  &8.74 &7.80 & 8.42&8.73 &7.36 & 8.21\\
    \bottomrule
  \end{tabular}
\end{table}

\subsection{Quantitative Results}

Table~\ref{tab:main} reports the quantitative results of different methods. Our method achieves the best results in VisFID, VisDensity and VisCoverage, which suggests that our method is able to generate high-fidelity designs that closely resemble realistic samples, while yielding great diversity. In addition, our method outperforms the other methods in DesignCLIP by large margins, highlighting its superior intention-alignment ability. Our method also produces high-quality layouts with the best alignment, the least occlusion of salient objects
and reasonable overlap between elements.

According to the VLM-based evaluation results presented in Table~\ref{tab:gpt5}, our method performs better than open baselines, while achieving an average score comparable to those of the commercial system (CanvaGPT) and a closed-source T2I model (Nano Banana 2). It is worth noting that, while such evaluation based on general-purpose VLMs has been widely used to measure the performance of recent text-to-design approaches, its reliability remains not validated and it is less consistent with human judgment than specialized metrics on some aspects, as found in a recent study~\cite{song2026laderein}.  

\subsection{User Study}
\label{sec:user_study}

\begin{table}[t]
  \centering
  \caption{
  User study results. The five dimension-specific columns report the percentage of pairwise comparisons where our method is preferred over another method.
  }
  \label{tab:user_study}
  \setlength{\tabcolsep}{6pt}
  \resizebox{0.48\textwidth}{!}{  \begin{tabular}{lcccccc}
    \toprule
    Method
    & \makecell{Intention \\ Alignment}
    & \makecell{Image}
    & \makecell{Layout}
    & \makecell{Typography}
    & \makecell{Color} \\
    \midrule
    OpenCOLE
      & 70.7 & 72.7 & 67.3 & 66.0 & 63.3 \\
    \midrule
    SD 3.5
      & 68.0 & 64.0 & 70.7 & 78.7 & 58.7 \\
    DALL$\cdot$E 3
      & 66.0 & 58.7 & 62.0 & 76.7 & 54.7 \\
    Nano Banana 2
      & 57.3 & 52.7 & 55.3 & 63.3 & 49.3 \\
    \midrule
    VLM
      & 62.7 & 58.0 & 66.0 & 62.7 & 58.0 \\
    \midrule
    CanvaGPT
      & 64.0 & 58.7 & 60.7 & 65.3 & 52.7 \\
    \bottomrule
  \end{tabular}
  }
\end{table}

\begin{table*}[t]
  \centering
  \caption{
  Ablation study on residual generative modeling. The best and second best results are in \textbf{bold} and \underline{underlined}, respectively
  }
  \label{tab:ablation_rgm}
  \setlength{\tabcolsep}{5pt}
  \begin{tabular}{lccccccc}
    \toprule
    Method
      & VisFID$\downarrow$
      & VisDensity$\uparrow$
      & VisCoverage$\uparrow$
      & DesignCLIP$\uparrow$
      & Alignment$\downarrow$
      & Overlap$\downarrow$
      & Occlusion$\downarrow$ \\
    \midrule
    No Prior
      & 94.62
      & 0.41
      & 0.58
      & 0.17
      & 0.83
      & 42.19
      & 26.45 \\
    Prior Only
      & \underline{71.24}
      & \underline{0.56}
      & \underline{0.82}
      & \underline{0.25}
      & \underline{0.72}
      & \underline{34.33}
      & \underline{15.24} \\
    PriDe (Ours)
      & \textbf{30.24}
      & \textbf{0.89}
      & \textbf{0.96}
      & \textbf{0.36}
      & \textbf{0.30}
      & \textbf{7.42}
      & \textbf{3.64} \\
    \bottomrule
  \end{tabular}
\end{table*}

\begin{table*}[t]
  \centering
  \caption{
  Ablation study on decoupled prior conditioning. The best and second best results are in \textbf{bold} and \underline{underlined}, respectively
  }
  \label{tab:ablation_dpc}
  \setlength{\tabcolsep}{5pt}
  \begin{tabular}{lccccccc}
    \toprule
    Method
      & VisFID$\downarrow$
      & VisDensity$\uparrow$
      & VisCoverage$\uparrow$
      & DesignCLIP$\uparrow$
      & Alignment$\downarrow$
      & Overlap$\downarrow$
      & Occlusion$\downarrow$ \\
    \midrule
    No Attn-based Conditioning
      & 71.27
      & 0.24
      & 0.28
      & 0.13
      & 0.39
      & 11.81
      & 22.35 \\
    No Decoupling
      & \underline{41.28}
      & \underline{0.68}
      & \underline{0.81}
      & \underline{0.31}
      & \underline{0.33}
      & \underline{8.96}
      & \underline{9.84} \\
    CrossAttn to Prior Latent
      & 53.67
      & 0.49
      & 0.62
      & 0.24
      & 0.36
      & 10.31
      & 17.62 \\
    PriDe (Ours)
      & \textbf{30.24}
      & \textbf{0.89}
      & \textbf{0.96}
      & \textbf{0.36}
      & \textbf{0.30}
      & \textbf{7.42}
      & \textbf{3.64} \\
    \bottomrule
  \end{tabular}
\end{table*}

\begin{table*}[t]
  \centering
  \caption{
  Effect of training data size on the performance of our method. 
  }
  \label{tab:data_efficiency}
  \setlength{\tabcolsep}{6pt}
  \begin{tabular}{lccccccc}
    \toprule
      Training Data
      & VisFID$\downarrow$
      & VisDensity$\uparrow$
      & VisCoverage$\uparrow$
      & DesignCLIP$\uparrow$
      & Alignment$\downarrow$
      & Overlap$\downarrow$
      & Occlusion$\downarrow$ \\
    \midrule
     10K & 30.24 & 0.89 & 0.96 & 0.36 & 0.30 & 7.42 & 3.64 \\
                                   7K & 32.48 & 0.83 & 0.93 & 0.35 & 0.35 & 7.58 & 3.68 \\
                                   5K & 33.12 & 0.78 & 0.88 & 0.34 & 0.39 & 7.81 & 3.78 \\
    \bottomrule
  \end{tabular}
\end{table*}

We further run a human evaluation comparing the results of different methods. For this evaluation, 30 design intentions are used, and for each input intention, we generate 7 designs, one by each of the 7 compared methods, to construct 6 pairwise comparisons, each of which comprises a pair of generated designs: one by our method and one by another method. This results in a total of 180 comparisons, which are evaluated by 36 participants. For each comparison, the participants are given a design intention and two designs in randomized order, and asked to choose which one is better in terms of each of the following fundamental factors: intention alignment, image, layout, typography and color. Each participant is assigned 25 different comparisons, so that each comparison is evaluated by 5 different participants.

The results are shown in Table~\ref{tab:user_study}. Our method is strongly preferred over all the other methods in terms of intention alignment, suggesting its strong intention-following capabilities. We note that, for intention alignment, our method outperforms both CanvaGPT and Nano Banana 2, which is in contrast to the above VLM-based evaluation results where the content relevance score of our method is lower than those of CanvaGPT and Nano Banana 2. This again confirms that the VLM-based metric does not well align with human judgments, and may not be a good proxy of human evaluations. For image quality, our method is preferred over Nano Banana 2 in 52.7\% of comparisons, while showing noticeably improved layout and typography compared with layered design generation approaches (CanvaGPT, OpenCOLE) that explicitly predict bounding box parameters and typographic attributes.

\subsection{Ablation Study}
\label{sec:ablations}

We ablate two important designs in our method: residual generative learning (Section \ref{sec:residual}) and decoupled prior conditioning (Section \ref{sec:prior_condition}).

\textit{Generative residual learning.} We try directly learning a generative model of \textit{target latents} $\mathbf{z}$, rather than residual latents $\mathbf{z}_\text{res}$, using the generator introduced in Section \ref{sec:res_model}. This model (\textit{No Prior}) does \textit{not} use any prior from the pre-trained models, and learns to generate designs from scratch. We also consider using only the prior model (Section \ref{sec:prior_model}) for design generation. This variant (\textit{Prior Only}) is equivalent to treating generated prior designs as final outputs, without refining them with the residual model (Section \ref{sec:res_model}).

The results are shown in Table~\ref{tab:ablation_rgm}. Learning to generate target latents leads to dramatic degradation across all the metrics, suggesting the difficulty of learning a generative model of layered graphic designs from limited data and implying the notable benefit of leveraging priors from pre-trained priors. Using the prior model underperforms our full method (with both prior model and residual model), demonstrating the importance of the residual model.

\textit{Decoupled prior conditioning.} We consider a variant (\textit{No Attn-based Conditioning}) where the decoupled prior conditioning is removed and the generator is conditioned on $\mathbf{z}_\text{prior}$ using Equation \ref{eq:z_prior_input}. We experiment with a simple way (\textit{No Decoupling}) to incorporate prior information from the prior design $\mathbf{x}_\text{prior}$ into the generator, which does not decouple multimodal tokens into $\mathbf{e}_\text{CLT}$ and $\mathbf{e}_\text{I}$, but rather concatenate them as a single sequence, and use a single cross-attention layer to attend to the whole sequence. We also try extracting $\mathbf{e}_\text{CLT}$ and $\mathbf{e}_\text{I}$ directly from the prior latent $\mathbf{z}_\text{prior}$. This variant (\textit{CrossAttn to Prior Latent}) employs compressed and coarse prior information in $\mathbf{z}_\text{prior}$, rather than rich and detailed information extracted from $\mathbf{x}_\text{prior}$.

The results are shown in Table~\ref{tab:ablation_dpc}. The variant without attention-based prior conditioning performs the worst in all the metrics, which shows the necessity of augmenting the residual latent generator by incorporating prior information into its internal blocks through cross-attention. When multimodal tokens from the prior design are not decoupled, the performance also degrades across all the metrics, validating the effectiveness  of handling the prior tokens of distinct modalities separately. Applying cross-attention to tokens in the prior latent performs worse than our method, suggesting the importance of extracting richer and finer-grained tokens from the prior design as the extra conditional prior.

\subsection{Effect of Training Data Scale}
\label{sec:data_efficiency}

A key advantage of using prior knowledge from the frozen pre-trained models in our approach is that it reduces the amount of design knowledge that the generative model needs to learn, thus improving data efficiency by lowering the demand for training data. To validate the data efficiency of our prior-informed approach, we investigate how performance changes as the number of training examples (layered graphic designs) is varied. For this experiment, besides the 10K training set, we construct two training sets with 7K and 5K samples, respectively, where the 7K set is a random subset of the 10K set and the 5K set is a random subset of the 7K set. 
The results are shown in Table~\ref{tab:data_efficiency}.

We make the following observations: 1) the results of our method across all the metrics only change slightly as the training data size reduces; 2) our method can still maintain competitive performance even in a low-data scenario, where only 5K samples are given: e.g., its VisFID (33.12) is still better than those for 5 out of the 6 other methods (shown in Table~\ref{tab:main}), and it remains the best in DesignCLIP (0.34) among all the methods; 3) when trained on only 5K samples, our method shows considerably improved performance across all the metrics, compared with the ``No Prior'' variant (Section \ref{sec:ablations}) that is trained on 10K samples (its results are shown in Table \ref{tab:ablation_rgm}).   
These results demonstrate that our method is data-efficient, and highlight the benefit of the proposed prior-informed design paradigm in data efficiency compared with the traditional pure learning-based scheme.

\section{Conclusion and Future Work}

This paper presents prior-informed design generation, a new text-to-design generation paradigm, which leverages rich multimodal priors in frozen pre-trained large language models and text-to-image models to alleviate the learning burden of design generation models, so that high generation quality can be achieved despite training on limited layered graphic design data. We develop a latent generative model, where we learn a distribution of residuals with respect to prior designs generated by the pre-trained models in the latent space, and take advantage of information contained in prior designs to facilitate the distribution learning. Our model outperforms existing layered design generation methods and state-of-the-art text-to-image models, producing high-fidelity layered outputs with great intention alignment, despite using only 10K layered designs in training. It also achieves promising data efficiency, maintaining good generation quality even when training data scale is small. We hope our work can pave the way towards building more data-efficient text-to-design models that are able to continuously push the state-of-the-art in generation performance, without demanding drastically scaled datasets of layered graphic designs.  

There are several interesting directions that we would like to explore in the future. \textit{Evaluation and integration of more pre-trained models.} Our method builds upon two pre-trained models: a LLM and a T2I model, which enables it to naturally benefit from rapid advances in these two model classes. We expect that our model’s performance will be boosted further with more advanced large-scale pre-trained models. We leave thorough investigation of effects of different pre-trained models as future work, and will explore integrating additional pre-trained models into our method, considering that they may provide complementary knowledge to that of the LLM and T2I model. 
\textit{Iterative refinement.} Our residual model can be viewed as a refinement model that adjusts prior designs towards higher quality. While the refinement is performed once to a prior design in our current method, it is possible to apply the residual model iteratively for progressive refinement where, at each iteration, the residual model is run on the generated design in the previous iteration. This would require storing generated target designs at different training stages and using them as ``prior designs'' during training,  so that the residual model can learn to handle prior designs of varying quality. \textit{Pre-trained design assessment knowledge.} Our current method focuses on leveraging generative knowledge in the LLM and T2I. We plan to investigate how to incorporate design assessment knowledge in pre-trained multimodal large language models (MLLMs), with excellent multimodal comprehension performance,  into the generation process. One possibility is to query a MLLM, as a judge, to rate the quality of the prior design, producing feedback in the form of scores or natural language descriptions, which will be used to guide the residual generation.  

\bibliographystyle{ACM-Reference-Format}
\bibliography{sample-base}

\end{document}

\sloppy

\maketitle

\section{Details of Design Plan Generation in the Prior Model}
\label{sec:supp_llm_prompt}

Given the input design intention, a pre-trained LLM is instructed to generate a design plan. The input text prompt to the LLM is created as follows. First, we retrieve three examples from the training set of layered design with design intentions, 
which have the most similar design intentions to the input design intention. The design intention similarity is measured using embeddings from a pre-trained CLIP text encoder. 
Each example comprises a design intention and its corresponding design plan, and is used as an in-context example to query the LLM. Then, we use the input intention and the obtained examples to build a shortlist of 10 fonts, from which the LLM is constrained to choose  when generating the design plan. Finally, the LLM's input prompt is constructed by combining the in-context examples, the font shortlist, a task description and the input design intention. We show an example input prompt below.

\begin{designpromptbox}
E1: [canvas_size,1500,500]
Intention:The design aims to promote cat ownership with a playful, cute aesthetic that appeals to pet lovers.
Output:
{
  "canvas_size": {
    "width": 1500,
    "height": 500
  },
  "elements": [
    {
      "category": "background",
      "bbox": {
        "x": 0,
        "y": 0,
        "w": 1500,
        "h": 500
      },
      "angle": 0.0
    },
    {
      "category": "svg",
      "bbox": {
        "x": 828,
        "y": 26,
        "w": 643,
        "h": 474
      },
      "angle": 0.0,
      "desc": "This layer features a charming illustration of three cats in a joyful embrace. A large orange tabby cat stands at the center, its eyes closed in happiness, with a heart symbol above its chest. To its left, a smaller orange tabby kitten raises its paws in excitement, while to its right"
    },
    {
      "category": "text",
      "bbox": {
        "x": 7,
        "y": 198,
        "w": 837,
        "h": 108
      },
      "angle": 0.0,
      "text": "Keep Calm and Get a Cat",
      "font_family": "Amatic Sc",
      "font_size": 108.3697738647461,
      "font_color": "#FFFFFF"
    }
  ]
}

E2: [canvas_size,419,298]
Intention:The design aims to promote cat ownership with a cheerful, cartoonish aesthetic that appeals to pet lovers.
Output:
{
  "canvas_size": {
    "width": 419,
    "height": 298
  },
  "elements": [
    {
      "category": "background",
      "bbox": {
        "x": 0,
        "y": 0,
        "w": 419,
        "h": 298
      },
      "angle": 0.0
    },
    {
      "category": "svg",
      "bbox": {
        "x": 28,
        "y": 75,
        "w": 365,
        "h": 223
      },
      "angle": 0.0,
      "desc": "This layer features a charming illustration of three cartoon cats against a white background. The largest cat, positioned centrally, holds a red heart between its paws, with two smaller cats flanking it\u2014one orange and one white\u2014both appearing joyful and affectionate. The cats have simple yet expressive faces with closed"
    },
    {
      "category": "text",
      "bbox": {
        "x": 68,
        "y": 26,
        "w": 284,
        "h": 36
      },
      "angle": 0.0,
      "text": "Keep Calm and Get a Cat",
      "font_family": "Amatic Sc",
      "font_size": 36.76700973510742,
      "font_color": "#FFFFFF"
    }
  ]
}

E3: [canvas_size,432,288]
Intention:The design aims to promote cat ownership with a playful, cartoonish aesthetic that emphasizes happiness and companionship among cats.
Output:
{
  "canvas_size": {
    "width": 432,
    "height": 288
  },
  "elements": [
    {
      "category": "background",
      "bbox": {
        "x": 0,
        "y": 0,
        "w": 432,
        "h": 288
      },
      "angle": 0.0
    },
    {
      "category": "svg",
      "bbox": {
        "x": 32,
        "y": 61,
        "w": 371,
        "h": 227
      },
      "angle": 0.0,
      "desc": "This layer features a charming cartoon illustration of three cats. The largest cat stands in the center, holding a red heart between its paws, while two smaller cats flank it\u2014one on each side\u2014smiling warmly. The cats have simple, cute designs with large eyes and whiskers, rendered in soft"
    },
    {
      "category": "text",
      "bbox": {
        "x": 111,
        "y": 16,
        "w": 258,
        "h": 33
      },
      "angle": 0.0,
      "text": "Keep Calm and Get a Cat",
      "font_family": "Amatic Sc",
      "font_size": 33.227264404296875,
      "font_color": "#FFFFFF"
    }
  ]
}

Font shortlist:
[Montserrat, Raleway, Open Sans, Roboto, Lato,
 Rubik, Nunito, Exo 2, Maven Pro, Pt Sans]

You are a design planner. You need to predict the layout for the query intention.
Return ONLY one valid JSON object. No explanations, no markdown fences, no extra words.
Do NOT reveal reasoning, chain-of-thought, planning, analysis, self-talk, or intermediate steps.
Do NOT write sentences like 'Okay', 'Let's think', 'First', or any discussion before the answer.
Start directly with the JSON object and end immediately after the closing brace, with no commentary before or after it.
I have already provided you with examples (E1, E2, ...) of intentions and their corresponding layouts above for reference. You need to predict layout for the query intention.
Layout quality rules:
- The overall composition should feel balanced, harmonious, and visually coherent.
- The elements array is back-to-front z-order: each later visual element is drawn over earlier elements. Account for this when choosing every bbox.
- Treat background and a truly full-canvas image as the canvas layer. Other image and svg elements are independent foreground layers.
- svg elements are decorative supporting elements by default, not the primary subject, unless the intention clearly requires otherwise.
- Assign distinct spatial regions to independent foreground images. Their bboxes should normally be disjoint; if overlap is necessary, keep it below 15% of the smaller image bbox.
- Place decorative svg elements around margins, corners, separators, or unused negative space. An svg should cover at most 20% of a main image bbox.
- Never give two non-background visual elements identical or nearly identical bboxes.
- Never place a large later image or svg over the center of an earlier main image. The primary subject and important details must remain visible.
- Use spacing and alignment to create groups instead of stacking visual elements on top of one another. Leave visible negative space between major subjects when possible.
- Preserve a clear visual hierarchy: primary subject first, decorative elements secondary, text readable.
- Do not place multiple major visual elements on top of each other unless the intention strongly demands it.
- If there is both an image element and svg elements, the image content should remain clearly visible.
- Every element must include angle in clockwise degrees around the center of its bbox. Use 0 for an unrotated element.
Output must be a JSON object with this structure:
{
  "canvas_size": {"width": <int>, "height": <int>},
  "elements": [
    {
      "category": "background|image|svg|text",
      "bbox": {"x": <int>, "y": <int>, "w": <int>, "h": <int>},
      "angle": <number>,
      "desc": "<string, required only for image/svg elements>",
      "text": "<string, required only for text elements>",
      "font_family": "<one font from the shortlist, required only for text elements>",
      "font_size": <number, required only for text elements>,
      "font_color": "<RGB or hexadecimal color, required only for text elements>"
    }
  ]
}
For text elements, omit the desc field and include text, font_family, font_size, and font_color.
The font_family value MUST be selected from the provided font shortlist.
For background elements, omit desc and all text-specific fields.
For image and svg elements, desc is required and should describe only that single isolated layer. For a non-canvas visual, describe the subject or ornament without an opaque background, panel, frame, or surrounding scene.
All bbox values must be integer pixel values.
The angle field is REQUIRED for every element, must be a finite number in [0, 360), and is clockwise rotation around the bbox center. The bbox is the unrotated element box.
Do not make most visual elements full-canvas unless that is truly required by the intention.
Do not stack many elements into the same bbox region.
Any text outside the JSON object is INVALID.

Query: [canvas_size,540,810]
Intention:The design aims to promote cat ownership with a playful, cute aesthetic that appeals to pet lovers.
The output must contain at most 12 elements.
Output(just predict the json, don't output any other information):
\end{designpromptbox}

Below, we show an example design plan generated by the LLM.

\begin{designplanbox}
{
  "canvas_size": {
    "width": 540,
    "height": 810
  },
  "elements": [
    {
      "category": "background",
      "bbox": {
        "x": 0,
        "y": 0,
        "w": 540,
        "h": 810
      },
      "angle": 0.0
    },
    {
      "category": "svg",
      "bbox": {
        "x": 17,
        "y": 340,
        "w": 48,
        "h": 48
      },
      "angle": 345.0,
      "desc": "A small decorative cluster of three rounded cat paw prints in warm pastel orange and soft pink, with clean, playful shapes and no background, creating a cute pet-themed accent along the left margin."
    },
    {
      "category": "svg",
      "bbox": {
        "x": 475,
        "y": 535,
        "w": 43,
        "h": 43
      },
      "angle": 12.0,
      "desc": "A delicate cluster of two small floating hearts, one coral red and one pastel pink, with smooth rounded contours and a cheerful hand-drawn appearance, isolated without a background."
    },
    {
      "category": "text",
      "bbox": {
        "x": 35,
        "y": 76,
        "w": 470,
        "h": 91
      },
      "angle": 0.0,
      "text": "ADOPT A CAT",
      "font_family": "Nunito",
      "font_size": 69,
      "font_color": "#6B4537"
    },
    {
      "category": "text",
      "bbox": {
        "x": 54,
        "y": 174,
        "w": 432,
        "h": 64
      },
      "angle": 0.0,
      "text": "A little love changes everything",
      "font_family": "Raleway",
      "font_size": 24,
      "font_color": "#D76B58"
    },
    {
      "category": "svg",
      "bbox": {
        "x": 52,
        "y": 274,
        "w": 436,
        "h": 392
      },
      "angle": 0.0,
      "desc": "A charming, colorful cartoon illustration of three affectionate cats grouped closely together, isolated without a background. A large orange tabby cat sits in the center with closed, happy eyes, rosy cheeks, curved whiskers, and soft orange stripes, gently holding a bright coral-red heart between its front paws. A smaller cream-colored kitten with orange patches sits on the left, raising one paw playfully, while a fluffy white kitten with light gray markings sits on the right, smiling with its eyes closed. All three cats have rounded proportions, expressive faces, tiny pink noses, soft outlines, and warm pastel shading. Small pink hearts float above their heads, reinforcing love, companionship, and the joy of cat ownership. The composition is balanced and symmetrical, with the cats clearly recognizable and their faces and central heart fully visible."
    },
    {
      "category": "text",
      "bbox": {
        "x": 38,
        "y": 706,
        "w": 464,
        "h": 47
      },
      "angle": 0.0,
      "text": "Find your purrfect companion!",
      "font_family": "Nunito",
      "font_size": 27,
      "font_color": "#6B4537"
    },
    {
      "category": "text",
      "bbox": {
        "x": 70,
        "y": 760,
        "w": 400,
        "h": 28
      },
      "angle": 0.0,
      "text": "MORE PURRS. MORE LOVE. MORE JOY.",
      "font_family": "Montserrat",
      "font_size": 14,
      "font_color": "#D76B58"
    }
  ]
}
\end{designplanbox}

\section{Input Intentions and Augmented Prompts}
\label{sec:supp_prior_final_intentions}

Below, we list the input design intentions used by our method to generate the results in Figure 1 of the main paper:
\begin{itemize}
    \item Row 1, Column 1:
    Create a cheerful promotional poster for a creative origami workshop designed for children and beginners. The poster should introduce the joy of paper folding and encourage people to join the class. Highlight the hands-on creative experience, colorful paper crafts, and an inviting atmosphere that inspires imagination and artistic exploration.
    \item Row 1, Column 2: 
    Design an elegant advertisement for a luxury perfume brand named Fleur de Sel. The campaign should evoke the feeling of a refreshing sea breeze and effortless femininity. Feature a sophisticated female model enjoying a peaceful seaside moment, conveying freshness, elegance, freedom, and the sensory experience of a refined fragrance.
    \item Row 1, Column 3:
    Create a charming invitation poster for a springtime floral tea party. The event celebrates friendship, flowers, and the pleasure of sharing tea in a peaceful garden atmosphere. Incorporate beautiful blooming flowers, delicate tea accessories, and a fresh seasonal mood to make the gathering feel warm and inviting.
    \item Row 1, Column 4:
    Create a sophisticated promotional poster for a fine-art photography exhibition titled ``Texture \& Detail''. The exhibition explores the beauty of natural forms through dramatic black-and-white photography, emphasizing delicate textures, intricate details, and artistic composition. The design should communicate a timeless, elegant, and contemplative photographic experience.
    \item Row 1, Column 5: 
    Design a minimalist promotional poster for an artistic collaboration initiative that celebrates creativity, craftsmanship, and thoughtful design. The visual concept should communicate the relationship between traditional artistic tools and modern creative expression. Emphasize simplicity, sophistication, and the value of collaborative artistic work.
    \item Row 2, Column 1:
    Create a promotional poster encouraging people to embrace fresh, organic, and vegetarian living. The design should celebrate natural ingredients, healthy eating habits, and sustainable food choices. Highlight the connection between nutritious vegetables, everyday wellness, and a balanced lifestyle, conveying freshness, vitality, and a love for nature.
    \item Row 2, Column 2:
    Create a promotional poster for the Copenhagen Modern Furniture Design Festival, celebrating contemporary furniture, interior aesthetics, and innovative living spaces. The event showcases modern furniture pieces and thoughtful home styling. Communicate the beauty of functional design, Scandinavian-inspired interiors, and the intersection of craftsmanship and contemporary lifestyles.
    \item Row 2, Column 3:
    The design intention is to promote a beauty and lifestyle event centered on natural elegance, skincare, and self-care. Emphasize the connection between beauty and nature, creating a graceful and welcoming atmosphere that inspires people to appreciate and enhance their natural beauty.
    \item Row 3, Column 1:
    Create an elegant promotional poster celebrating the beauty and expressiveness of ballet and contemporary dance. The design should capture a dancer performing a graceful movement, highlighting flexibility, balance, strength, and artistic freedom. Convey the idea of navigating life with poise and flexibility through the language of movement. 
    \item Row 3, Column 2:
    Create a promotional poster for a creative design inspiration platform that shares daily ideas, graphic design trends, and artistic discoveries. Encourage designers and creative enthusiasts to follow the platform and subscribe for regular inspiration. The campaign should communicate creativity, visual exploration, and access to an engaging design community.
    \item Row 3, Column 3:
    Create an attractive travel advertisement promoting a tropical getaway for people seeking relaxation and adventure. Showcase the beauty of a paradise destination with crystal-clear water, sunny skies, and lush palm trees. Inspire audiences to escape their daily routines, plan their dream vacation, and experience a refreshing seaside retreat.
    \item Row 3, Column 4:
    Design a promotional poster for a healthcare clinic offering free health checks to the local community. The campaign aims to encourage people to take preventive health measures and make regular medical checkups accessible. Communicate trust, professionalism, and care while highlighting the free service and its scheduled date.
    \item Row 3, Column 5:
    The design intention is to promote environmental sustainability and the importance of nurturing nature for a better future. Highlight plant growth, environmental care, and the collective responsibility to protect the environment, conveying a message of hope, growth, and sustainability.
\end{itemize}

The GPT-augmented input prompts used by the text-to-image models to generate the results in Figure 4 of the main paper are listed as follows: 

\begin{itemize}
  \item Row 1: The design features a serene scene of a couple lying in bed under a quilted silk duvet, their heads close together, suggesting intimacy and relaxation. The background is softly lit, enhancing the tranquil atmosphere. A large white heart-shaped graphic overlays the left side of the image, containing the text ``Nothing Feels As Good As Luxury Silk Linen'' along with the website ``ilovesilklinen.com.'' The color palette is muted, primarily consisting of greys and blues, which complements the luxurious feel of silk linens. The overall mood conveyed is one of comfort, luxury, and peacefulness.
  \item Row 2: The design features a dark blue background adorned with colorful confetti and a festive banner at the top. The main focus is a whimsical cupcake illustration topped with candles, stars, and sprinkles, creating a cheerful birthday party atmosphere. The text ``AWESOME LIST OF BIRTHDAY FREEBIES'' is prominently displayed above the cupcake, emphasizing the celebratory theme and the offer of free gifts. The overall aesthetic is bright, playful, and inviting, capturing the excitement of birthdays and encouraging viewers to discover special birthday treats.
  \item Row 3: The design features a warm, inviting scene with a teacher assisting students at desks, set against a soft orange background. The text ``BEST OFFER'' is prominently displayed in large, bold green letters, emphasizing the special deal being offered for World Teachers' Day. A logo depicting books and leaves adds an educational touch, reinforcing the theme. The overall mood is positive and appreciative of teachers' contributions.
  \item Row 4: The design features a clean, modern layout with a warm color palette dominated by orange and beige tones. A large image of a cozy living room setting serves as the background, highlighting plush cushions and a neutral color scheme. The right side displays product information in bold red text, listing prices for a sofa, chair, table, and an ``all set'' option, all under the brand name ``WABENO STORE.'' The overall mood is inviting and stylish, aimed at attracting customers interested in high-quality home furnishings at reasonable prices.
  \item Row 5: The design features a close-up shot of various nail polish bottles and white beads against a dark background, creating a luxurious and minimalist look. The text ``New Shades'' and ``Already Available'' is prominently displayed in white and green fonts, emphasizing the new product launch. The brand name ``NEEBING'' is positioned at the top center, accompanied by a logo featuring a stylized bird. The color palette includes gold, teal, black, and white, contributing to the sophisticated and elegant aesthetic.
  \item Row 6: The design features a neatly arranged wooden desk with an Apple iMac, scattered papers, and a pencil holder filled with colorful pencils. A rolled-up blueprint lies nearby, suggesting architectural or engineering work. The background showcases shelves with books, plants, and a hard hat, reinforcing a creative and productive setting. The overall aesthetic is warm and inviting, with natural light enhancing the cozy ambiance.
\end{itemize}

The input intentions used by our method to produce the results in Figure 5 of the main paper are:

\begin{enumerate}
  \item[(a)] Create a delicate, nature-inspired design featuring a bird perched on a berry-covered branch, encouraging people to unleash their creativity and share their flash fiction stories.
  \item[(b)] Create a romantic charity event poster featuring vibrant watercolor flowers, inviting people to a dating auction and highlighting its support for local youth programs.
  \item[(c)] Create an elegant beauty services advertisement featuring a sophisticated woman in a black hat and pearl jewelry, conveying luxury, confidence, and refined beauty.
  \item[(d)] Create an environmental awareness poster featuring a lush forest canopy and bold natural imagery, promoting forest conservation and encouraging participation in tree-planting activities.
  \item[(e)] Create a heartfelt charity campaign design featuring hands holding red hearts, inspiring compassion and encouraging donations to support the local community.
  \item[(f)] The design intention is to create a bold mountain bike promotional poster, highlighting the bike's exceptional off-road capabilities on rugged and challenging mountain trails.
\end{enumerate}

\section{Additional Qualitative Results}
\label{sec:supp_more_comparisons}

\begin{figure*}[p]
  \centering
  \includegraphics[width=\textwidth]{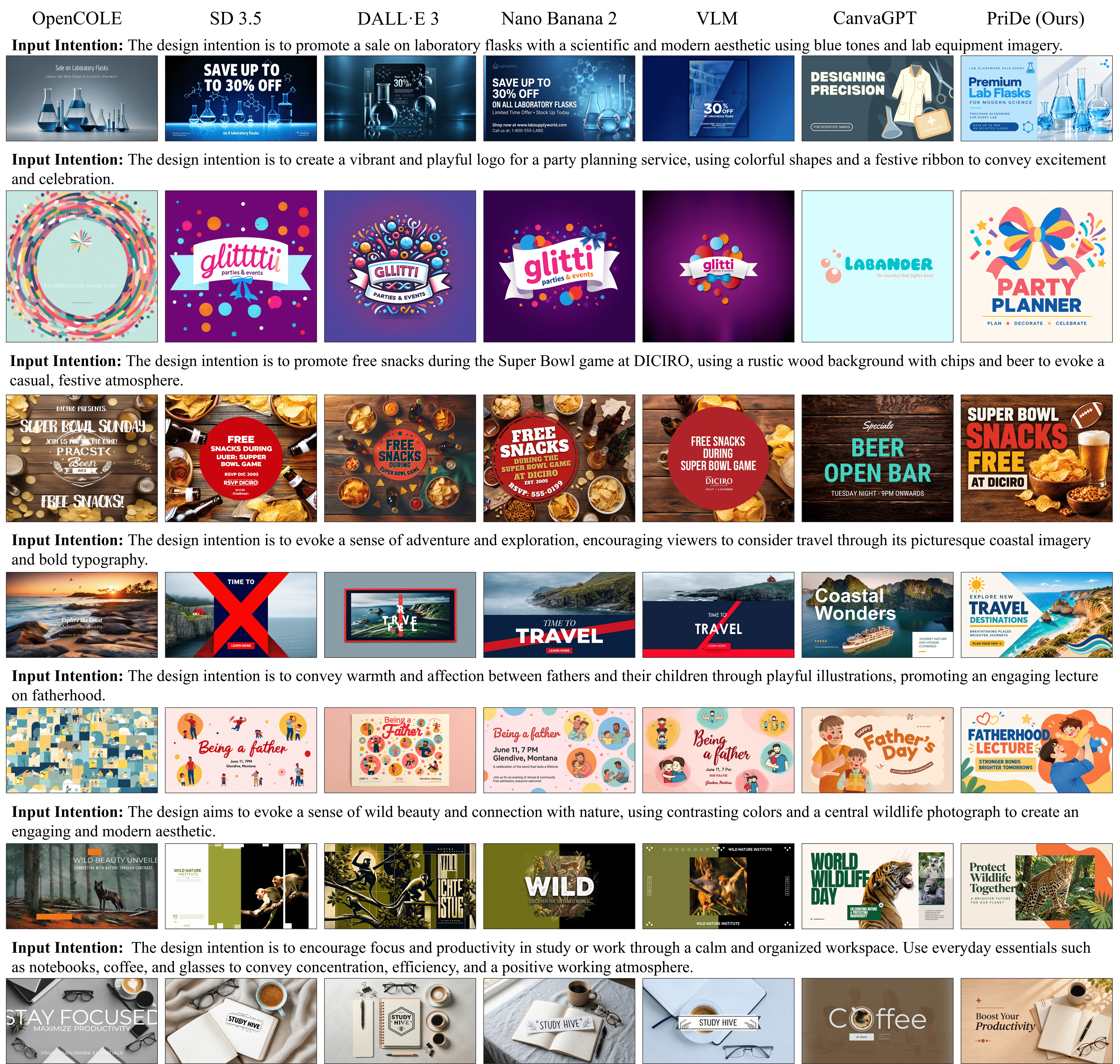}
  \caption{Qualitative comparison of different methods. Detailed prompts augmented from the input intentions are input to SD 3.5, DALL$\cdot$E 3 and Nano Banana 2.}
  \Description{Seven rows of design comparisons for laboratory flasks, a party-planning logo, Super Bowl snacks, coastal travel, a fatherhood lecture, wildlife, and a study poster.}
  \label{fig:supp_more_comparisons}
\end{figure*}

Figure~\ref{fig:supp_more_comparisons} shows an additional visual comparison of different methods. 
The GPT-augmented input prompts for the text-to-image models are listed below:
\begin{itemize}
    \item Row 1: 
    The design features a dark blue background with a lighter blue gradient overlay, creating a sleek and scientific atmosphere. The main focus is on large white text announcing ``SAVE UP TO 30\% OFF'' on all laboratory flasks, with smaller white text below providing contact information. The background includes images of glass laboratory flasks and a molecular structure, reinforcing the theme. The overall look is clean and professional, designed to attract customers interested in laboratory equipment.
    \item Row 2: The logo features a white ribbon banner displaying the brand name ``glitti'' in bold pink letters, accompanied by the tagline ``parties \& events.'' The design incorporates cheerful scattered circles in shades of blue, orange, and red, creating a playful and festive atmosphere. A small blue ribbon bow adds another celebratory detail against the deep purple background. The overall aesthetic is colorful, lively, and distinctive, conveying the brand's fun personality and its focus on party planning and events.
    \item Row 3: The design features a top-down view of a rustic wooden table with bowls of crispy chips and bottles of beer, creating a casual, festive atmosphere. A prominent red circular overlay announces ``FREE SNACKS DURING SUPER BOWL GAME,'' alongside the DICIRO brand name, its establishment year of 2005, and an RSVP phone number. The overall aesthetic is warm, bold, and inviting, combining rustic food photography with eye-catching promotional graphics to encourage customers to enjoy free snacks while watching the big game.
    \item Row 4: The design features a striking contrast between a serene coastal photograph and bold graphic elements. The top half showcases a tranquil scene of rocky cliffs meeting the sea under an overcast sky, with a small red house perched on the hillside, evoking a sense of isolation and natural beauty. Below, a deep navy blue background displays the word ``TRAVEL'' in large white letters, crossed by a vibrant red diagonal stripe, creating a dynamic visual impact. The phrase ``TIME TO'' appears above ``TRAVEL,'' and ``LEARN MORE'' is placed within a red rectangular button at the bottom. The overall composition combines minimalist editorial design, strong typography, and contrasting colors to convey the excitement of discovering new destinations.
    \item Row 5: The design features a light pink background adorned with colorful circles containing playful illustrations of fathers and their children engaging in activities such as playing, flexing muscles, and hugging. The title ``Being a father'' is prominently displayed in a bold red cursive font, with event details such as ``June 11, 7 PM'' and ``Glendive, Montana'' included below. The overall aesthetic is warm, cheerful, and approachable, celebrating the special bond between fathers and their children while promoting the fatherhood lecture.
    \item Row 6: The design features a split background with olive green on the left and black on the right, creating a striking visual contrast. The central photograph showcases two monkeys climbing a tree branch, bathed in warm natural light, emphasizing their natural grace and agility. The text ``WILD NATURE INSTITUTE'' is prominently displayed at the top and bottom, reinforcing the theme of wildlife preservation and education. Small white squares along the top edge add subtle geometric details, while vertical ``INSTITUTE'' text boxes frame the composition, balancing organic imagery with a structured modern aesthetic.
    \item Row 7: The design features a minimalist composition on a soft, textured surface. A lined notebook lies open, accompanied by a steaming cup of coffee and a pair of glasses. The central element is a white banner with the text “STUDY HIVE” in bold, black letters, flanked by simple line art. The color palette is neutral, emphasizing light blues, whites, and browns, creating a calm and focused atmosphere.
\end{itemize}

\begin{figure*}[t]
  \centering
  \includegraphics[width=\textwidth]{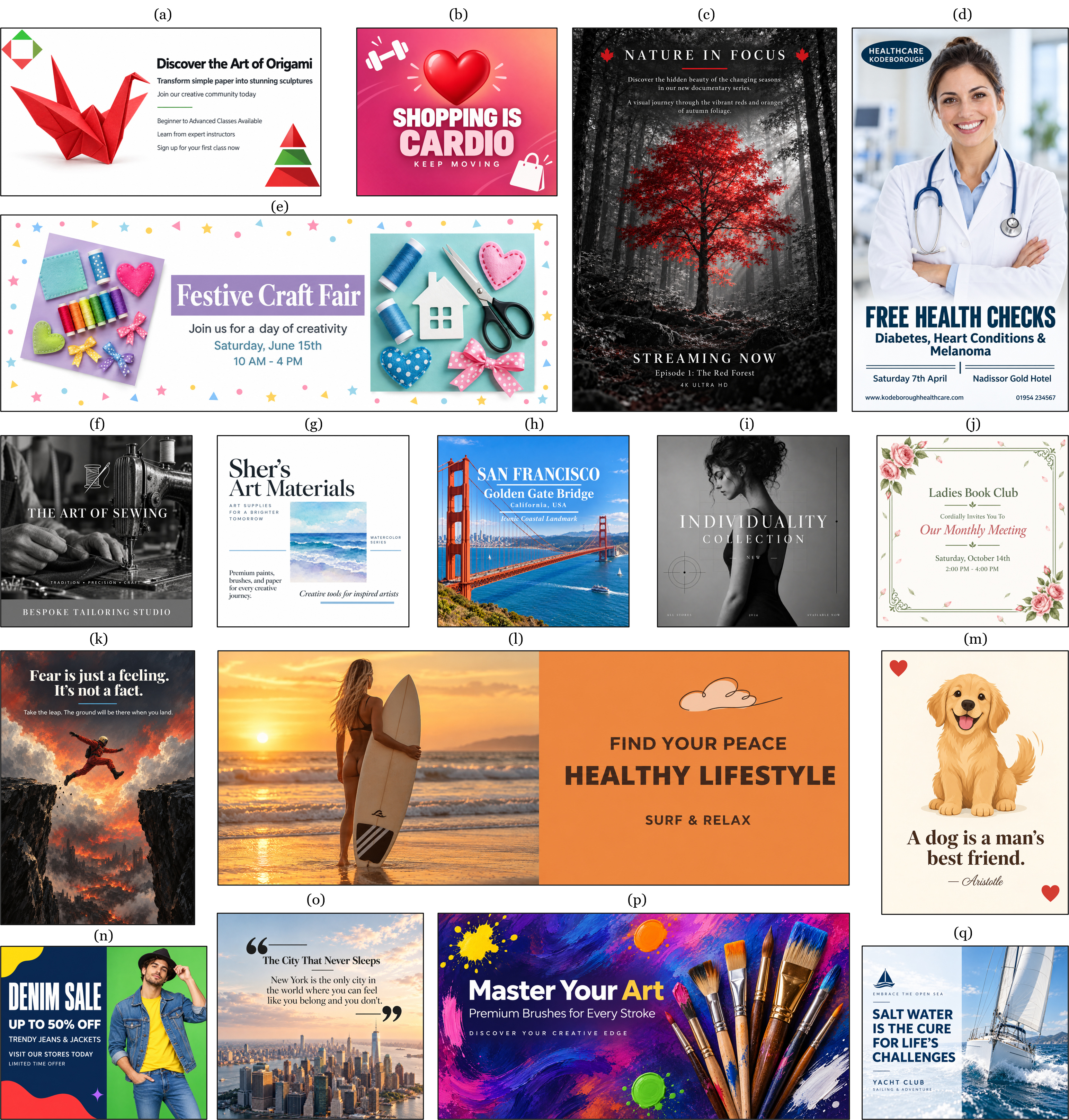}
  \caption{
  Designs generated by our method.
  }
  \label{fig:more_results}
\end{figure*}

Figure~\ref{fig:more_results} presents more results generated by our method. The input design intentions for the results are:
\begin{enumerate}
    \item[(a)] 
    Create an educational promotional poster for an origami class that introduces beginners to the art of paper folding. Encourage people to explore their creativity by transforming simple sheets of paper into beautiful sculptures. Highlight the availability of classes for different skill levels and invite people to join a creative learning community.
    \item[(b)] 
    Design a playful promotional poster celebrating shopping as a fun way to stay active. The concept humorously compares shopping activities with physical exercise, encouraging people to enjoy walking around stores while indulging in their favorite pastime. Create an energetic and cheerful atmosphere that combines fitness motivation with the excitement of shopping.
    \item[(c)] 
    Create a dramatic promotional poster for a nature documentary series titled ``Nature in Focus''. The series explores the beauty of changing seasons and the hidden wonders of natural landscapes. Highlight the vibrant red and orange colors of autumn foliage against a mysterious forest environment, inviting viewers to discover the beauty of the natural world.
    \item[(d)] 
    Design a promotional poster for a healthcare clinic offering free health checks to the local community. The campaign aims to raise awareness of preventive healthcare and encourage people to undergo regular medical examinations. Highlight the availability of checks for diabetes, heart conditions, and melanoma while communicating trust, professionalism, and accessibility.
    \item[(e)] 
    Create a cheerful promotional poster for a festive craft fair celebrating creativity and handmade artistry. The event invites visitors to explore handmade decorations, sewing crafts, and unique creative products while enjoying a day of artistic activities. Highlight the event date and time, creating a colorful and welcoming atmosphere that encourages families and craft enthusiasts to attend.
    \item[(f)] 
    Design an elegant promotional poster for a bespoke tailoring studio that celebrates the traditional craftsmanship of sewing. Showcase the artistry behind creating carefully tailored garments, emphasizing precision, attention to detail, and timeless techniques. Communicate the value of handmade craftsmanship and the beauty of personalized fashion.
    \item[(g)] 
    Create a minimalist promotional poster for Sher's Art Materials, a creative supply store offering high-quality tools and materials for artists. Highlight the importance of premium paints, brushes, and paper in supporting artistic expression. Communicate the idea that quality creative tools inspire better artwork and help artists bring their ideas to life.
    \item[(h)] 
    Design a travel promotional poster showcasing San Francisco and its iconic Golden Gate Bridge. Celebrate the city's scenic coastal landscape, recognizable architecture, and vibrant urban atmosphere. The poster should inspire travelers to explore this famous California destination and experience its unique combination of natural beauty and cultural attractions.
    \item[(i)] 
    Create a sophisticated fashion advertisement for a collection titled ``Individuality''. The campaign celebrates personal identity, self-expression, and the beauty of embracing one's uniqueness. Feature an artistic fashion portrait that communicates confidence and individuality, creating a refined and contemporary visual identity for a modern fashion collection.
    \item[(j)] 
    Design an elegant invitation poster for a ladies' book club monthly meeting. The gathering provides an opportunity for women who enjoy reading to come together, share their favorite books, and engage in meaningful conversations. Highlight the meeting date and time while creating a warm, welcoming, and sophisticated atmosphere that encourages participation.
    \item[(k)] 
    Create an inspirational motivational poster encouraging people to overcome fear and pursue their dreams. The central message is that fear is an emotional obstacle rather than an absolute reality. Use the idea of taking a courageous leap into the unknown to communicate resilience, determination, and the importance of believing in oneself when facing life's challenges.
    \item[(l)] 
    Design a promotional poster encouraging people to embrace a healthy and balanced lifestyle through surfing, relaxation, and outdoor activities. Present surfing as a way to reconnect with nature, relieve stress, and maintain physical and mental well-being. Communicate a positive message about finding inner peace through an active and refreshing lifestyle.
    \item[(m)] 
    Create a heartwarming inspirational poster celebrating the special bond between humans and dogs. Highlight the loyalty, companionship, and unconditional affection that dogs bring into people's lives. Use a friendly and adorable dog illustration to communicate warmth, happiness, and the timeless message that pets are cherished members of the family.
    \item[(n)] 
    Design an energetic promotional poster advertising a denim fashion sale offering up to 50\% off. Showcase trendy jeans and jackets while encouraging customers to visit the store and explore the latest denim collection. Communicate affordability, contemporary fashion, and the excitement of limited-time shopping offers to attract young fashion-conscious consumers.
    \item[(o)] 
    Create an inspirational travel poster celebrating the vibrant energy and endless possibilities of New York City. Highlight the city's iconic skyline and its reputation as a place full of opportunities, ambition, and diverse experiences. Convey the feeling that New York is a city where people can discover their dreams, find inspiration, and create their own stories.
    \item[(p)] 
    Design a vibrant promotional poster for a premium artist paintbrush collection. Showcase high-quality brushes designed to support artists in achieving precision, creativity, and expressive freedom in every stroke. Emphasize the relationship between professional artistic tools and creative excellence, encouraging artists to explore their potential and master their craft.
    \item[(q)] 
    Create a promotional poster for a yacht club that celebrates sailing and ocean adventures as a way to escape everyday stress. Highlight the beauty and excitement of navigating open waters, experiencing the freedom of the sea, and embracing new challenges. Communicate the refreshing and adventurous spirit of a sailing lifestyle.
\end{enumerate}

